\documentclass{iopjournal}

\usepackage{amsmath,amssymb}
\usepackage{booktabs}
\usepackage{microtype}
\usepackage{placeins}
\usepackage{cite}
\usepackage[normalem]{ulem}

\begin{document}
\pagestyle{plain}

\title{Static self-force on a non-minimally coupled scalar charge in a thin-shell gravastar}

\author{Bokai Zhang$^1$\orcid{0009-0004-8123-1894}, 
Qing Gao$^2$\orcid{0000-0003-3797-4370}, 
Yungui Gong$^{3,1,*}$\orcid{0000-0001-5065-2259},
Xuchen Lu$^{3}$\orcid{0000-0002-9093-9059} and Chao Zhang$^2$\orcid{0000-0001-8829-1591}}

\affil{$^1$School of Physics, Huazhong University of Science and Technology, 1037 LuoYu Rd, Wuhan, Hubei 430074, China}

\affil{$^2$School of Physical Science and Technology, Southwest University, Chongqing 400715, China}

\affil{$^3$Zhejiang Key Laboratory of Extreme Universe, Institute of Fundamental Physics and Quantum Technology, Department of Physics, School of Physical Science and Technology, Ningbo University, Ningbo, Zhejiang 315211, China}

\email{gongyungui@nbu.edu.cn}


\begin{abstract}
Outside a Schwarzschild black hole, a static scalar charge experiences zero self-force for any Ricci coupling $\xi$. 
However, outside the gravastar of mass $M$ and radius $R$, the static scalar charge experiences nonzero self-force.
In this paper, we derive regularized mode sums on both sides of the gravastar and evaluate them in closed form to first order in $M/R$, recovering the far-zone force $2\xi q^2 M/r_0^3$ for a charge $q$ at radius $r_0$ and a sign reversal near the centre at $\xi = 1/5$. 
At finite compactness, large-angular-momentum asymptotics reveal a near-shell inverse-distance divergence reversing sign at $\xi = 1/4$, where it softens to a logarithmic divergence whose coefficient vanishes at $M/R = 2/5$, leaving a finite one-sided sum. 
Redshift-amplified shell curvature drives smooth monopole reversals prior to any Green-function pole: for $\xi = 1/2$, an exterior force zero escapes to infinity at $M/R \simeq 0.274$, well below the first static pole at $M/R \simeq 0.436$. 
A quadratic-form proof establishes that the first nodeless monopole poles bound the exact linear stability window for all angular modes, marking the onset of shell- and core-localised scalar instabilities.
\end{abstract}

\section{Introduction}\label{sec:intro}

The detection of gravitational waves from binary black holes and neutron stars has established a new observational route to strong-field gravity and the physics of compact objects~\cite{LIGOScientific:2016aoc,LIGOScientific:2017vwq,LIGOScientific:2026sit}. 
Planned space-based observatories such as the Laser Interferometer Space Antenna (LISA)~\cite{Danzmann:1997hm,LISA:2017pwj}, TianQin~\cite{TianQin:2015yph} and Taiji~\cite{Hu:2017mde} will target low-frequency gravitational waves, including signals from extreme-mass-ratio inspirals (EMRIs). 
The long phase histories of EMRIs make even small corrections to orbital motion important for waveform modelling and parameter inference. 
In the small-mass-ratio regime, these corrections arise from the small body's interaction with the regular part of its own metric perturbation and are described by gravitational self-force theory~\cite{Poisson:2011nh,Barack:2018yvs}.

A point charge in curved spacetime interacts with the regular part of its own field, experiencing a self-force that depends on both local geometry and the global boundary conditions encoded in the Green function~\cite{DeWitt:1960fc,Quinn:2000wa,Detweiler:2002mi}. The modern self-force programme combines first-order equations of motion~\cite{Mino:1996nk,Quinn:1996am}, mode-sum regularisation~\cite{Barack:1999wf}, two-timescale and second-order frameworks~\cite{Hinderer:2008dm,Pound:2012nt,Wardell:2021fyy}, and puncture or effective-source methods~\cite{Barack:2007jh,Vega:2007mc,Wardell:2011gb}. Recent analytic source constructions and circular- and eccentric-orbit implementations further develop this computational framework~\cite{Zhang:2025eqz,Zhang:2026gdk,Lu:2026jzh,Lu:2026xmj}. In addition to those dynamical cases, a charge held at rest in a curved spacetime is also subject to a self-force~\cite{Khusnutdinov:2020mkz}. The curvature of spacetime distorts the field generated by the point charge, so that the field is no longer isotropic around the charge, which could give rise to a nonzero self-force acting on the charge. In static configurations, the total bare field of a scalar charge is determined globally. The singular part of total bare field is determined by local geometry~\cite{Casals:2012qq}. Thus the regular field which is responsible for self-force depends on the global structure of spacetime~\cite{Davidson:2018vqe}. Two compact objects with different internal structures, even if they have the same Schwarzschild exterior, can yield different static scalar self-forces~\cite{Drivas:2010wz}.

The static scalar self-force has been calculated in various spacetime backgrounds. A static scalar charge outside a Schwarzschild black hole experiences zero self-force~\cite{Burko:1999zy,Wiseman:2000rm,Cho:2007jj}. This result holds for arbitrary Ricci coupling because the Schwarzschild geometry is Ricci-flat. It does not extend to a generic static charge outside the Kerr static limit, which experiences a nonzero azimuthal self-force~\cite{Ottewill:2012aj}. The Schwarzschild scalar result also contrasts with the outward Smith--Will force on a static electric charge~\cite{Linet:1976sq,Smith:1980tv}. The absence of an event horizon yields a nonzero self-force for horizonless compact objects, such as massive spherical shells~\cite{Burko:2000yx}, spherical thin-shell wormholes~\cite{RubindeCelis:2013rai}, constant-density Schwarzschild stars~\cite{Shankar:2007xx,Seenivasan:2025ysy}, and relativistic polytropes~\cite{Isoyama:2012in}. In the weak-field far zone, a nonminimally coupled scalar charge outside a material body experiences the universal, radius-independent leading force $2\xi q^2 M/r_0^3$~\cite{Pfenning:2000zf}. Finite-size structure and the differentiability of the material boundary enter subleading multipoles and near-surface asymptotics, as illustrated by the logarithmic surface divergence of a conformally coupled scalar near a constant-density star~\cite{Seenivasan:2025ysy}.

Gravastars allow these boundary-sensitive effects to be separated analytically. Proposed as horizonless alternatives to black holes consisting of a de Sitter core, a transition layer, and a Schwarzschild exterior~\cite{Mazur:2001fv,Mazur:2004fk,Cattoen:2005he}, they admit a tractable thin-shell idealisation constructed via the Israel junction conditions~\cite{Israel:1966rt,Visser:2003ge,Carter:2005pi}. Previous work has contrasted thin-shell gravastars with black holes through quasinormal oscillation spectra~\cite{Chirenti:2007mk,Pani:2009ss}, resonant EMRI excitation~\cite{Pani:2010em}, and static multipolar tidal deformability (Love numbers)~\cite{Pani:2015tga,Cardoso:2017cfl} (see~\cite{Cardoso:2019rvt} for a broader review). For a static scalar test charge, the exterior matching coefficients $\mathcal{E}_l$ serve as static scalar multipolar response coefficients, quantifying how the interior core and surface layer modify the vacuum Schwarzschild Green function. Because the bulk geometries on both sides of the shell are known in closed form, one can isolate the respective contributions of the core and the shell across both weak and strong fields.

Nonminimal curvature coupling, $\xi\mathcal R\phi^2$, provides a controlled way to vary the bulk and surface responses. Permitted by general covariance and required among the counterterms of interacting scalar field theory in curved spacetime~\cite{Birrell:1982ix}, the coupling spans minimal ($\xi = 0$) and conformal ($\xi = 1/6$) scalar fields~\cite{Callan:1970ze}. Studies in wormholes and cylindrical thin-shell geometries have already shown that varying $\xi$ can reverse the force direction, alter near-shell singularities, and excite Green-function resonances~\cite{Bezerra:2009wj,Taylor:2012mv,Tomasini:2017dbb,Tomasini:2019qhb}. In the continuous-metric thin-shell gravastar studied here, $\mathcal{R}$ vanishes identically throughout the Schwarzschild exterior, yet carries opposite signs in the de Sitter core ($\mathcal{R} = 12H^2 > 0$) and on the thin shell (a negative distributional contribution arising from the positive surface pressure). Since the same coupling $\xi$ enters both the interior bulk equation and the derivative jump across the shell, the exterior regular field is governed by a competition between the core and the shell that becomes strongly amplified by gravitational redshift as the compactness $M/R$ increases.

Curvature coupling also alters the spectrum of source-free scalar perturbations. In relativistic stars and thin-shell spacetimes, suitable values of $\xi$ produce exponentially growing modes~\cite{Mendes:2013ija,Mendes:2014vna}, a classical instability related to quantum vacuum amplification~\cite{Lima:2010na,Landulfo:2012nz,Lima:2013uya,Santiago:2015bve}. Related curvature-induced instabilities occur at the linear onset of spontaneous scalarisation in dynamical scalar--tensor theories~\cite{Damour:1993hw,Doneva:2022ewd}; the nonlinear scalarised equilibria of those theories lie outside the present test-field model. Properly accounting for this spectrum is essential when interpreting static nonminimally coupled self-forces~\cite{Tomasini:2019qhb}: radial zeros of the self-force, cancellations in its large-$l$ local expansion, and static poles of the Green function are distinct phenomena, and beyond the first scalar-instability threshold an invertible stationary problem yields only a formal static response rather than the generic late-time retarded field.

We extend the minimally coupled scalar field in gravastar~\cite{Zhang:2026zqs}to a scalar field with arbitrary curvature coupling $\xi$ on both sides of the shell. We construct exact regularised mode sums for interior and exterior charges, evaluate them in closed form to first order in $M/R$, and perform a finite-compactness large-$l$ analysis that uncovers a three-tier near-shell singularity hierarchy: a generic inverse-distance divergence reversing sign at $\xi = 1/4$, a logarithmic divergence reversing sign at $M/R = 2/5$, and a finite one-sided high-$l$ sum at $(\xi, M/R) = (1/4, 2/5)$. At finite compactness, we show that redshift-amplified shell curvature drives a smooth sign reversal of the exterior monopole (inducing an inverse-square-root escape of radial force zeros to infinity) strictly before the first static Green-function pole is reached. Finally, a quadratic-form proof demonstrates that the first nodeless monopole poles $\xi_\pm(M/R)$ bound the exact linear stability window for all angular modes $l \ge 0$, separating a shell-localised instability ($\xi > \xi_+$) from a core-localised instability ($\xi < \xi_-$).

The paper is organised as follows. Section~\ref{sec:setup} specifies the geometry of gravastar, distributional curvature, homogeneous radial solutions, and regularised mode sums. 
Section~\ref{sec:analytic} derives the closed-form weak-field self-force alongside the finite-compactness large-$l$ and near-shell asymptotics. 
Section~\ref{sec:numeric} investigates finite-compactness force reversals, bulk--shell monopole competition, and radial zero branches. 
Section~\ref{sec:stability} locates the static monopole poles, establishes their equivalence to linear instability thresholds via a quadratic-form argument, and computes the pole residues. 
Section~\ref{sec:disc} summarises our conclusions and discusses the limitations of the fixed-background thin-shell idealisation. 
Throughout this work, we use geometric units $G = c = 1$ and metric signature $(-+++)$.

\section{Model setup and regularised mode sums}
\label{sec:setup}

\subsection{Gravastar geometry and scalar junction conditions}
\label{sec:geometry}

We consider a static scalar charge in the spacetime of a thin-shell gravastar, consisting of a de Sitter interior with curvature radius $H^{-1}$ and a Schwarzschild exterior of mass $M$, joined across a static thin shell at areal radius $r = R > 2M$. In Schwarzschild-like coordinates, the line element takes the form
\begin{equation}
 \label{eq:metric}
 \mathrm{d}s^2 = -f(r)\,\mathrm{d}t^2 + f(r)^{-1}\,\mathrm{d}r^2 + r^2\,\mathrm{d}\Omega^2,
\end{equation}
with metric function
\begin{equation}
 f(r) =
 \begin{cases}
  1 - H^2 r^2, & r < R,\\
  1 - 2M/r,    & r > R.
 \end{cases}
\end{equation}
For the gravastar model, we simply require the metric to be continuous across the shell, which fixes $H^2 = 2M/R^3$. 
The massless scalar field satisfies
\begin{equation}
 \label{eq:field}
 (\Box - \xi\mathcal{R})\phi = -4\pi\rho_{\mathrm{s}},
 \quad
 \rho_{\mathrm{s}}(x^\mu)
 = q\int \frac{\delta^{(4)}\bigl(x^\mu - z^\mu(\tau)\bigr)}{\sqrt{-g}}\,\mathrm{d}\tau,
\end{equation}
where $\xi$ is the dimensionless coupling to the Ricci scalar $\mathcal{R}$, and $z^\mu(\tau)$ is the particle's worldline parametrised by proper time $\tau$.
From the line element~(\ref{eq:metric}), the Ricci scalar $\mathcal{R}$ is
\begin{equation}
 \label{eq:curvature}
 \mathcal{R} = 12H^2\Theta(R - r) - \frac{6M}{R^2}\delta(r - R),
\end{equation}
where $\Theta$ is the Heaviside step function and $\delta(r - R)$ is normalised with respect to the radius $r$.
Exploiting spherical symmetry, the scalar self-force on the rest charge at the radius $r_0$ is purely radial
\begin{equation}
 F_r = q\left.\partial_r\phi_{\mathrm{R}}\right|_{r=r_0,\,\theta=0},
\end{equation}
where $\phi_{\mathrm{R}}$ denotes the regular part of the scalar field.
Throughout this work, we present our results in terms of the dimensionless self-force $\mathfrak{f} = r_0^2 F_r / q^2$. 

Since the static configuration with the charge on the polar axis is axisymmetric, we expand the scalar field in Legendre polynomials,
\begin{equation}\label{LP}
 \phi(r,\theta) = \sum_{l=0}^{\infty}\psi_l(r)P_l(\cos\theta).
\end{equation}
Substituting equation~(\ref{LP}) into the field equation~(\ref{eq:field}), the radial mode equation is
\begin{equation}
 \label{eq:radial}
 (r^2 f\psi_l')'
 - \bigl[l(l+1) + \xi r^2\mathcal{R}\bigr]\psi_l
 = -q(2l+1)\sqrt{f_0}\,\delta(r - r_0),
\end{equation}
where $f_0=f(r_0)$.
Each radial mode $\psi_l(r)$ is continuous at both the shell and the particle. 
Integrating equation~(\ref{eq:radial}) across $r = R$ and $r = r_0$, and substituting equation~(\ref{eq:curvature}), we obtain the junction conditions
\begin{equation}
 \label{eq:jumps}
 [r^2 f\psi_l']_R = -6\xi M\psi_l(R),
 \quad
 [r^2 f\psi_l']_{r_0} = -q(2l+1)\sqrt{f_0}.
\end{equation}
The jump at $r = r_0$ is fixed by the scalar charge, whereas the jump at $r = R$ arises from the non-minimal coupling to the distributional shell curvature. Consequently, even though the Schwarzschild exterior is Ricci-flat, $\xi$ still imprints on the exterior field through both the interior curvature term and the shell matching condition at $r = R$.

\subsection{Homogeneous radial solutions}
\label{sec:homog}

To construct the radial Green function, we require two homogeneous solutions of equation~(\ref{eq:radial}): one regular at the centre ($r = 0$) and one decaying at spatial infinity ($r \to \infty$). 
We first write a basis of solutions on each side of the shell and then match them across $r = R$ using equation~(\ref{eq:jumps}).

In the de Sitter interior, we introduce the dimensionless variables $z = H^2 r^2$ and $\psi_l(r) = r^\sigma U(z)$. For $\sigma = l$ or $\sigma = -l - 1$, the homogeneous part of equation~(\ref{eq:radial}) reduces to the Gauss hypergeometric equation for $U(z)$, yielding the radial solutions
\begin{equation}
 \label{eq:basis}
  U_\sigma(r) = r^\sigma\,{}_2F_1\!\left(
  a_\sigma, b_\sigma; \sigma + \tfrac{3}{2}; z\right),
  \end{equation}
where
  \begin{equation}
  a_\sigma = \tfrac{1}{2}\left(\sigma + \tfrac{3}{2} + \nu\right),
  \quad
  b_\sigma = \tfrac{1}{2}\left(\sigma + \tfrac{3}{2} - \nu\right),
  \quad
  \nu^2 = \tfrac{9}{4} - 12\xi.
\end{equation}
Since $\sigma + \tfrac{3}{2}$ is a half-integer in both cases, the hypergeometric function is well-defined for all $l \ge 0$. We denote this interior basis by $u_l = U_l$ and $v_l = U_{-l-1}$. Near the centre, $u_l \sim r^l$ and $v_l \sim r^{-l-1}$, so regularity selects $u_l$. Both solutions remain real when $\nu$ is purely imaginary, as $a_\sigma$ and $b_\sigma$ then form a complex-conjugate pair. Because the radial equation is in Sturm--Liouville form, the weighted Wronskian is constant; evaluating it as $r \to 0$ gives
\begin{equation}
 r^2 f\left(u_l v_l' - u_l' v_l\right) = -(2l + 1).    
\end{equation}

In the Schwarzschild exterior, the change of variable $x = r/M - 1$ transforms the homogeneous radial equation into Legendre's equation. We adopt the standard Legendre functions of the first and second kind, $P_l(x)$ and $Q_l(x)$, which are real-valued for $x > 1$. The solution $Q_l(x)$ decays at infinity, and the weighted Wronskian is
\begin{equation}
 r^2 f\left(P_l\,\partial_r Q_l - Q_l\,\partial_r P_l\right) = -M.
\end{equation}

\subsection{Exterior and interior regularised self-force}
\label{sec:modes}

For a charge on either side of the shell, each radial mode $\psi_l(r)$ is constructed from two homogeneous solutions of equation~(\ref{eq:radial}): let $\varphi_l^{<}(r)$ denote the solution regular at the centre ($r = 0$) and $\varphi_l^{>}(r)$ the solution decaying at spatial infinity ($r \to \infty$), each continued across $r = R$ using the shell junction condition~(\ref{eq:jumps}). Continuity of $\psi_l(r)$ at the particle radius $r_0$ fixes the mode up to an overall constant $C_l$,
\begin{equation}
 \label{eq:rmode}
 \psi_l(r) = C_l\,\varphi_l^{<}(r_<)\,\varphi_l^{>}(r_>),
 \quad
 r_< = \min(r, r_0), \quad r_> = \max(r, r_0),
\end{equation}
so that $\psi_l$ tracks $\varphi_l^{<}$ for $r < r_0$ and $\varphi_l^{>}$ for $r > r_0$. Evaluating the one-sided radial derivatives as $r \to r_0^\pm$ and imposing the source jump in equation~(\ref{eq:jumps}) yields
\begin{equation}
 \label{eq:CW}
 C_l\,\mathcal{W}_l[\varphi_l^{<}, \varphi_l^{>}] = -q(2l + 1)\sqrt{f_0},
 \quad
 \mathcal{W}_l[\varphi_l^{<}, \varphi_l^{>}]
 \equiv r^2 f\bigl(\varphi_l^{<}\partial_r\varphi_l^{>} - \varphi_l^{>}\partial_r\varphi_l^{<}\bigr).
\end{equation}
Because the homogeneous equation is in Sturm--Liouville form, the weighted Wronskian $\mathcal{W}_l$ is constant within each smooth region and continuous across $r = R$ (where the shell jump cancels in the antisymmetric combination), so this relation determines $C_l$ for both charge locations. On the polar axis ($\theta = 0$), where $P_l(1) = 1$, each multipole contributes $q\,\partial_r\psi_l$ directly to the radial force.

\paragraph*{Exterior charge ($r_0 > R$).}
Outside the shell, the asymptotically decaying solution is $\varphi_l^{>}(r) = Q_l(x)$. To obtain $\varphi_l^{<}(r)$ in the exterior, we continue the centre-regular interior solution $u_l(r)$ across $r = R$ and normalise its exterior form as $\varphi_l^{<}(r) = P_l(x) + \mathcal{E}_l Q_l(x)$. Dividing the shell condition~(\ref{eq:jumps}) by the common field value at $r = R$ defines the dimensionless logarithmic derivative just outside the shell,
\begin{equation}
 \Lambda_l \equiv R\frac{\partial_r\varphi_l^{<}(R^+)}{\varphi_l^{<}(R^+)}
 = \frac{R}{M}\,\frac{P_l'(X) + \mathcal{E}_l Q_l'(X)}{P_l(X) + \mathcal{E}_l Q_l(X)},
\end{equation}
where $X = R/M - 1$ and primes on $P_l$ and $Q_l$ denote $x$-derivatives. Matching this to the interior value via equation~(\ref{eq:jumps}) and solving for $\mathcal{E}_l$ gives
\begin{equation}
 \label{eq:E}
 \begin{aligned}
  \Lambda_l &= \frac{R u_l'(R)}{u_l(R)} - \frac{6\xi M}{R f_R}, \\
  \mathcal{E}_l &= \frac{\Lambda_l P_l(X) - (R/M) P_l'(X)}
                        {(R/M) Q_l'(X) - \Lambda_l Q_l(X)}.
 \end{aligned}
\end{equation}
Whenever $u_l(R)$ is small or vanishes, dividing by $u_l(R)$ is avoided by multiplying both the numerator and denominator of $\mathcal{E}_l$ by $u_l(R)$ and replacing $\Lambda_l u_l(R)$ with $R u_l'(R) - 6\xi M u_l(R)/(R f_R)$; in particular, continuity at $u_l(R) = 0$ directly implies $P_l(X) + \mathcal{E}_l Q_l(X) = 0$, and hence $\mathcal{E}_l = -P_l(X)/Q_l(X)$.

Adding a multiple of $Q_l$ leaves the exterior Wronskian unchanged, so $\mathcal{W}_l[P_l + \mathcal{E}_l Q_l, Q_l] = \mathcal{W}_l[P_l, Q_l] = -M$. The source jump therefore fixes $C_l = q(2l + 1)\sqrt{f_0}/M$, giving the exterior field mode
\begin{equation}
 \label{eq:outsidefield}
 \psi_l(r) = \frac{q(2l + 1)\sqrt{f_0}}{M}
 \left[P_l(x_<) + \mathcal{E}_l Q_l(x_<)\right] Q_l(x_>),
\end{equation}
where $x_< = \min(x, x_0)$ and $x_> = \max(x, x_0)$. In the reference problem of an identical static charge outside a Schwarzschild black hole of mass $M$, regularity at the event horizon selects $P_l(x)$ as the inner solution, so the Schwarzschild reference mode is precisely the $P_l(x_<) Q_l(x_>)$ term in equation~(\ref{eq:outsidefield}). Subtracting this reference field isolates the difference mode
\begin{equation}
 \Delta\psi_l(r) = \frac{q(2l + 1)\sqrt{f_0}}{M}\,\mathcal{E}_l Q_l(x) Q_l(x_0),
\end{equation}
which is smooth at $r = r_0$ . Since the regularised self-force vanishes identically outside a Schwarzschild black hole for any $\xi$~\cite{Wiseman:2000rm,Cho:2007jj}, differentiating $\Delta\psi_l(r)$ with respect to the field point $r$ at fixed source radius $r_0$ (using $\partial_r Q_l(x) = Q_l'(x)/M$) and then taking $r \to r_0$ yields the full gravastar self-force,
\begin{equation}
 \label{eq:out}
 F_r^{\mathrm{out}}
 = \frac{q^2\sqrt{f_0}}{M^2}
 \sum_{l=0}^{\infty} (2l + 1)\mathcal{E}_l Q_l(x_0) Q_l'(x_0).
\end{equation}
At fixed $M$ and $r_0$, all information about the de Sitter core and the thin shell enters the exterior self-force solely through the matching coefficients $\mathcal{E}_l$.

\paragraph*{Interior charge ($r_0 < R$).}
Inside the shell, the centre-regular solution is simply $\varphi_l^{<}(r) = u_l(r)$. To construct $\varphi_l^{>}(r)$ for $r_0 < r < R$, we continue the decaying exterior mode $Q_l(x)$ inwards across $r = R$ and normalise its interior continuation as $w_l(r) = v_l(r) + k_l u_l(r)$. Solving the shell jump condition~(\ref{eq:jumps}) for the interior logarithmic derivative $D_l \equiv w_l'(R)/w_l(R)$—with the positive sign on the shell term following from $[a]_R = a(R^+) - a(R^-)$, since the exterior derivative is known and the interior derivative is sought—determines $k_l$:
\begin{equation}
 \label{eq:k}
 D_l = \frac{Q_l'(X)}{M Q_l(X)} + \frac{6\xi M}{R^2 f_R},
 \quad
 k_l = \frac{D_l v_l(R) - v_l'(R)}{u_l'(R) - D_l u_l(R)}.
\end{equation}
Adding $k_l u_l$ to $v_l$ leaves the interior Wronskian invariant, $\mathcal{W}_l[u_l, w_l] = \mathcal{W}_l[u_l, v_l] = -(2l + 1)$, which cancels the factor $2l + 1$ in the source jump and yields the interior mode
\begin{equation}
 \psi_l(r) = q\sqrt{f_0}\,u_l(r_<) w_l(r_>),
 \quad r, r_0 < R.
\end{equation}
Although $\psi_l(r)$ is continuous at $r = r_0$, its radial derivative jumps across the particle, giving two distinct one-sided bare force modes:
\begin{equation}
\begin{split}
F_{r,l}^{+} &\equiv q\lim_{r \to r_0^+}\partial_r\psi_l(r)
           = q^2\sqrt{f_0}\,u_l(r_0) w_l'(r_0), \\
F_{r,l}^{-} &\equiv q\lim_{r \to r_0^-}\partial_r\psi_l(r)
           = q^2\sqrt{f_0}\,u_l'(r_0) w_l(r_0).
\end{split}
\end{equation}
In mode-sum regularisation~\cite{Barack:1999wf,Casals:2012qq}, the leading $O(l + 1/2)$ singular terms carry opposite signs in the two one-sided limits and cancel identically upon averaging. Substituting $w_l = v_l + k_l u_l$ into the averaged bare mode gives
\begin{equation}
 \overline{F}_{r,l}
 \equiv \frac{F_{r,l}^{+} + F_{r,l}^{-}}{2}
 = q^2\sqrt{f_0}
   \left[\tfrac{1}{2}(u_l v_l)' + k_l u_l u_l'\right]_{r=r_0}.
\end{equation}
At a fixed interior radius $r_0 < R$, the reflected contribution proportional to $k_l$ is exponentially suppressed at large $l$ (see section~\ref{sec:surface}), so the constant large-$l$ limit of $\overline{F}_{r,l}$ is fixed solely by the local WKB asymptotics $u_l v_l \sim (r\sqrt{f})^{-1}$. Differentiating this leading term yields the regularisation parameter
\begin{equation}
 \label{eq:B}
 \begin{aligned}
  B_r &= \frac{q^2\sqrt{f_0}}{2}
         \left.\frac{\mathrm{d}}{\mathrm{d}r}\!\left(\frac{1}{r\sqrt{f(r)}}\right)\right|_{r=r_0} \\
      &= -\frac{q^2}{2r_0^2}\left(1 + \frac{r_0 f_0'}{2f_0}\right)
       = -\frac{q^2}{2r_0^2}\frac{1 - 2H^2 r_0^2}{1 - H^2 r_0^2},
 \end{aligned}
\end{equation}
where $f_0' = f'(r_0)$. Subtracting $B_r$ from each averaged mode removes the remaining singular part and yields the regularised interior self-force~\cite{Casals:2012qq},
\begin{equation}
 \label{eq:in}
 F_r^{\mathrm{in}}
 = \sum_{l=0}^{\infty}
 \left\{
  q^2\sqrt{f_0}
  \left[\tfrac{1}{2}(u_l v_l)' + k_l u_l u_l'\right]_{r=r_0}
  - B_r
 \right\}.
\end{equation}

Because the leading WKB product $(r\sqrt{f})^{-1}$ depends only on the metric function, $B_r$ is independent of $\xi$. At a fixed interior point, curvature coupling enters only at subleading order in the local large-$l$ expansion, so the regularised interior modes generically decay as $(l + 1/2)^{-2}$. By contrast, subtracting the full Schwarzschild reference field in equation~(\ref{eq:out}) cancels the entire local series in the exterior, leaving exponentially decaying difference modes. Both force formulae rely on the linear independence of $\varphi_l^{<}$ and $\varphi_l^{>}$: whenever a nontrivial homogeneous solution satisfies both boundary conditions simultaneously, the denominators of $\mathcal{E}_l$ and $k_l$ vanish (equivalently, the weighted Wronskian of the unnormalised matched solutions vanishes) and the static Green function develops a pole. We analyse these static poles and their relation to linear scalar stability in section~\ref{sec:stability}.

\section{Analytical limits: small compactness and the shell boundary}
\label{sec:analytic}

Before evaluating the exact mode sums numerically, we extract two complementary analytical regimes: a closed-form perturbative expansion at small compactness, and a finite-compactness large-$l$ asymptotic analysis governing the interior tail and the near-shell divergences.

\subsection{Closed-form self-force at small compactness}
\label{sec:weak}

We expand the interior and exterior mode sums to first order in $\epsilon = M/R$, holding the dimensionless charge position $y = r_0/R \neq 1$ and the curvature coupling $\xi$ fixed. For an interior charge, the local part of the regularised force in equation~(\ref{eq:in}) sums to zero at this order, as shown in appendix~\ref{app:weak}. The remaining mode sums involve geometric powers $y^{2l+1}$ inside and $y^{-(2l+1)}$ outside, both of which evaluate in closed form to
\begin{equation}
 \label{eq:weak}
 \mathfrak{f}^{a} = \epsilon\bigl[S_a^{(0)}(y) + \xi S_a^{(1)}(y)\bigr]
 + O(\epsilon^2),
 \quad a \in \{\mathrm{in}, \mathrm{out}\},
\end{equation}
where $S_a^{(0)}$ reproduces the minimally coupled result of~\cite{Zhang:2026zqs} and $S_a^{(1)}$ is the linear coupling coefficient.

For an exterior charge ($y > 1$), we obtain
\begin{equation}
 \label{eq:weakout}
 \begin{aligned}
  S_{\mathrm{out}}^{(0)}(y)
  &= \frac{3}{8}\left[
     \frac{3y^3 - y}{y^2 - 1}
     - (3y^2 + 1)\operatorname{arctanh}(1/y)
     \right], \\
  S_{\mathrm{out}}^{(1)}(y)
  &= -\frac{3y}{y^2 - 1} - 6y
     + (3 + 6y^2)\operatorname{arctanh}(1/y).
 \end{aligned}
\end{equation}
For an interior charge ($0 < y < 1$), the corresponding functions are
\begin{equation}
 \label{eq:weakin}
 \begin{aligned}
  S_{\mathrm{in}}^{(0)}(y)
  &= \frac{3}{8}\left[
     \frac{y - 3y^3}{1 - y^2}
     - (1 + 3y^2)\operatorname{arctanh} y
     \right], \\
  S_{\mathrm{in}}^{(1)}(y)
  &= \frac{3y}{1 - y^2} - 6y
     + (3 + 6y^2)\operatorname{arctanh} y.
 \end{aligned}
\end{equation}
Both regions share the same functional form upon interchanging $\operatorname{arctanh}(1/y)$ and $\operatorname{arctanh} y$.

Expanding equations~(\ref{eq:weakout}) and~(\ref{eq:weakin}) in the three asymptotic limits reveals a sequence of critical couplings:
\begin{itemize}
 \item \emph{Far exterior ($r_0 \gg R$).} Expanding equation~(\ref{eq:weakout}) yields
 \begin{equation}
  \label{eq:weakfar}
  F_r^{\mathrm{out}}
  = \frac{q^2 M}{r_0^3}
  \left[
   2\xi + \frac{2}{5}(1 - 2\xi)\frac{R^2}{r_0^2}
   + O\!\left(\frac{R^4}{r_0^4}\right)
  \right].
 \end{equation}
 For $\xi \neq 0$, the leading force is the radius-independent monopole $2\xi q^2 M/r_0^3$, agreeing with the universal weak-curvature result of Pfenning and Poisson~\cite{Pfenning:2000zf}.
 Its coefficient $2\xi M$ reflects the partial cancellation between the positive de Sitter core and the negative thin shell. 
 At minimal coupling ($\xi = 0$), the monopole vanishes identically and the leading force reduces to the radius-dependent dipole $2q^2 M R^2/(5r_0^5)$~\cite{Zhang:2026zqs}, whereas at $\xi = 1/2$ the first-order dipole vanishes while the monopole survives.

 \item \emph{Near the centre ($r_0 \ll R$).} The equation~(\ref{eq:weakin}) gives
 \begin{equation}
  \label{eq:centre}
  F_r^{\mathrm{in}}
  = (10\xi - 2)\frac{q^2 M r_0}{R^4}
  + O\!\left(\frac{q^2 M r_0^3}{R^6}\right).
 \end{equation}
 The linear force is directed towards the centre for $\xi < 1/5$ and away from it for $\xi > 1/5$.
 In particular, for conformal coupling ($\xi = 1/6$), the weak-field force is inward near the centre, $F_r^{\mathrm{in}} \simeq -q^2 M r_0/(3R^4)$, and outward far outside, $F_r^{\mathrm{out}} \simeq q^2 M/(3r_0^3)$.
 If gravitational and external holding forces cancel in equilibrium, the gradient of equation~(\ref{eq:centre}) contributes $(2 - 10\xi)q^2 M/(mR^4)$ to the squared radial oscillation frequency of a test particle of mass $m$ (stabilising for $\xi < 1/5$ and destabilising for $\xi > 1/5$).

 \item \emph{Near the shell ($y \to 1^\pm$).} The rational terms in equations~(\ref{eq:weakout}) and~(\ref{eq:weakin}) yield the same leading pole in the signed separation $y - 1$,
 \begin{equation}
  \mathfrak{f}^{a} \sim \frac{3\epsilon(1 - 4\xi)}{8(y - 1)}
  \quad (\xi \neq 1/4).
 \end{equation}
For minimal coupling, the closed-form weak-field expressions in Eqs.~\eqref{eq:escape} and \eqref{eq:Uma} of Ref.~\cite{Zhang:2026zqs} already contain this inverse-distance pole on the two sides of the shell.
The near-shell asymptotics stated in the discussion of those equations require a correction: the logarithmic term is subleading to the pole in the signed separation $y-1$.

The sign flip across $y = 1$ means that the shell repels the charge on both sides for $\xi < 1/4$ and attracts it on both sides for $\xi > 1/4$. At $\xi = 1/4$, the inverse-distance pole cancels identically and the full first-order coefficient simplifies to
\begin{equation}
S_a^{(0)}(y) + \tfrac{1}{4} S_a^{(1)}(y)
= \tfrac{3}{8}\bigl[(1 + y^2)\operatorname{arctanh} t - y\bigr],
\end{equation}
where $t = y$ in the interior and $t = 1/y$ in the exterior. The weak-field force then diverges logarithmically to $+\infty$ (directed towards increasing $r$ on both sides) as $y \to 1^\pm$.
\end{itemize}
Because this perturbative expansion holds at fixed $y \neq 1$, we now turn to the exact large-$l$ asymptotics to establish the near-shell behaviour at finite compactness.

\subsection{Local large-$l$ expansion in the interior}
\label{sec:local}

Introduce the dimensionless radius $\rho = r/R$, the metric weight $p(\rho) = \rho^2 f$, and $\lambda = l + 1/2$. Changing variables to the Liouville coordinate $\tau_{\mathrm{L}}$ defined by $\mathrm{d}\tau_{\mathrm{L}} = \mathrm{d}\rho/\sqrt{p}$ and rescaling the radial mode as $\chi = p^{1/4}\psi_l$, the smooth homogeneous part of equation~(\ref{eq:radial}) becomes
\begin{equation}
 \label{eq:V}
 \frac{\mathrm{d}^2\chi}{\mathrm{d}\tau_{\mathrm{L}}^2} = (\lambda^2 + V)\chi,
 \quad
 V = \xi R^2\mathcal{R}_{\mathrm{bulk}}\rho^2 - \frac{1}{4} + \frac{p''}{4}
     - \frac{(p')^2}{16p},
\end{equation}
where primes on $p$ and $V$ denote $\rho$-derivatives throughout this section. In the de Sitter core, the product of the growing and decaying local WKB solutions admits an asymptotic expansion in even inverse powers of $\lambda$. 
Subtracting the singular constant~(\ref{eq:B}), the dimensionless force is
\begin{align}
 \label{eq:local}
 \mathfrak{f}_l^{\mathrm{in}}
 &= \frac{C_2}{\lambda^2} + \frac{C_4}{\lambda^4} + O(\lambda^{-6})
    + \mathfrak{f}_l^{\mathrm{sh},\mathrm{in}}, \\
 \label{eq:C2}
 C_2 &= \frac{\epsilon y^2}{2}
        \left[\frac{2 - 12\xi}{1 - z} + \frac{1 + 2z}{4(1 - z)^2}\right],
 \quad z = H^2 r_0^2 = 2\epsilon y^2.
\end{align}
The explicit expression for $C_4$ and the rational tail-subtraction formulae used to accelerate the interior sum are given in appendix~\ref{app:conv}, together with mode-by-mode numerical convergence checks.

The leading local coefficient $C_2$ vanishes along the position-dependent coupling curve
\begin{equation}
 \label{eq:tunexi}
 \xi_*(\epsilon, y) = \frac{3 - 2z}{16(1 - z)}.
\end{equation}
In the weak-field limit ($z \to 0$), this reduces to $\xi = 3/16$, where $\nu = 0$ in equation~(\ref{eq:basis}). At finite compactness, however, $\xi = 3/16$ leaves a nonzero residual $C_2 = 3\epsilon^2 y^4/[4(1-z)^2]$, so the steeper $\lambda^{-4}$ decay of the raw regularised modes shifts to $\xi_*(\epsilon, y)$ (for example, $\xi_* = 11/56$ at $\epsilon = 1/4$ and $y = 1/2$; see appendix~\ref{app:conv}).

\subsection{Surface reflection and hierarchy of shell divergences}
\label{sec:surface}

Short-wavelength reflection from the thin shell is governed by the positive Liouville distance between the charge and the shell on each side:
\begin{equation}
 \label{eq:distance}
 \begin{aligned}
  d_- &= \int_y^1 \frac{\mathrm{d}\rho}{\rho\sqrt{1 - 2\epsilon\rho^2}}
       = \log\frac{1 + \sqrt{1 - 2\epsilon y^2}}{y\bigl(1 + \sqrt{1 - 2\epsilon}\bigr)}, \\
  d_+ &= \int_1^y \frac{\mathrm{d}\rho}{\rho\sqrt{1 - 2\epsilon/\rho}}
       = \operatorname{arcosh}(y/\epsilon - 1) - \operatorname{arcosh}(1/\epsilon - 1).
 \end{aligned}
\end{equation}
At $\rho = 1$, both the geometric discontinuity $[p']_R = 6\epsilon$ and the scalar junction condition~(\ref{eq:jumps}) enter the derivative $\partial_{\tau_{\mathrm{L}}}\chi = p^{3/4}\partial_\rho\psi_l + \tfrac{1}{4}p^{-1/4}p'\psi_l$. Combining the geometric contribution $+3\epsilon/(2\sqrt{f_R})$ with the non-minimal coupling contribution $-6\xi\epsilon/\sqrt{f_R}$ gives a clean $\delta$-function matching condition for $\chi$:
\begin{equation}
 \label{eq:g}
 [\partial_{\tau_{\mathrm{L}}}\chi]_R = g\chi_R,
 \quad
 g = \frac{3\epsilon(1 - 4\xi)}{2\sqrt{f_R}}.
\end{equation}
Because the high-$l$ reflection amplitude depends on the lowest-order discontinuity in the Schrödinger-like equation~(\ref{eq:V}), the near-shell singularity organises into a three-tier hierarchy controlled by $g$ and the bulk potential $V$:

\paragraph*{Generic coupling ($\xi \neq 1/4$).}
When $g \neq 0$, matching local exponential modes $e^{\pm\lambda\tau_{\mathrm{L}}}$ across the shell gives a reflection amplitude $-g/(2\lambda) + O(\lambda^{-2})$. Round-trip propagation between the particle and the shell supplies the exponential factor $e^{-2\lambda d_\pm}$, and radial differentiation introduces opposite signs on the two sides:
\begin{equation}
 \label{eq:reflected}
 \mathfrak{f}_l^{\mathrm{sh},\mathrm{in}}
 \sim -\frac{3\epsilon(1 - 4\xi)}{4\sqrt{f_R f_0}}\,e^{-2\lambda d_-},
 \quad
 \mathfrak{f}_l^{\mathrm{out}}
 \sim +\frac{3\epsilon(1 - 4\xi)}{4\sqrt{f_R f_0}}\,e^{-2\lambda d_+}.
\end{equation}
In the exterior, $\mathfrak{f}_l^{\mathrm{out}}$ consists solely of this reflected contribution because the entire local Schwarzschild field has been subtracted in equation~(\ref{eq:out}). As $y \to 1^\pm$, we have $d_\pm \sim |y - 1|/\sqrt{f_R}$, and summing the geometric series in~(\ref{eq:reflected}) yields the finite-compactness shell asymptotic
\begin{equation}
 \label{eq:shell}
 \mathfrak{f} \sim \frac{3\epsilon(1 - 4\xi)}{8\sqrt{f_R}\,(y - 1)},
 \quad \xi \neq \tfrac{1}{4}.
\end{equation}
The factor $1 - 4\xi$ is exact at all compactnesses: the shell repels the charge on both sides for $\xi < 1/4$ and attracts it on both sides for $\xi > 1/4$, matching the coupling threshold found for cylindrical thin shells~\cite{Tomasini:2017dbb}.

\paragraph*{Cancelled derivative jump ($\xi = 1/4$, $\epsilon \neq 2/5$).}
At $\xi = 1/4$, the geometric and scalar derivative jumps cancel identically ($g = 0$), and reflection is instead governed by the finite step in the bulk potential, $\Delta V = V_{\mathrm{in}}(1) - V_{\mathrm{out}}(1)$:
\begin{equation}
 \label{eq:quarter}
 \Delta V = \frac{3\epsilon(2 - 5\epsilon)}{4f_R},
 \quad
 \mathfrak{f}_l^{\mathrm{sh}}
 \sim \frac{\Delta V}{4\sqrt{f_0}\,\lambda}\,e^{-2\lambda d_\pm}
 \quad (\epsilon \neq 2/5).
\end{equation}
Summing $e^{-2\lambda d_\pm}/\lambda$ replaces the inverse-distance pole by a logarithmic divergence with the same sign on both sides of the shell:
\begin{equation}
 \label{eq:log}
 \mathfrak{f} \sim \frac{3\epsilon(2 - 5\epsilon)}{16 f_R^{3/2}}
 \log\frac{1}{|y - 1|},
 \quad \xi = \tfrac{1}{4}, \quad \epsilon \neq \tfrac{2}{5}.
\end{equation}
Unlike the weak-field limit, this logarithmic divergence reverses direction at finite compactness: it points towards increasing $r$ for $\epsilon < 2/5$, but towards decreasing $r$ for $\epsilon > 2/5$.

\begin{figure}[htbp]
\centering
\includegraphics[width=\linewidth]{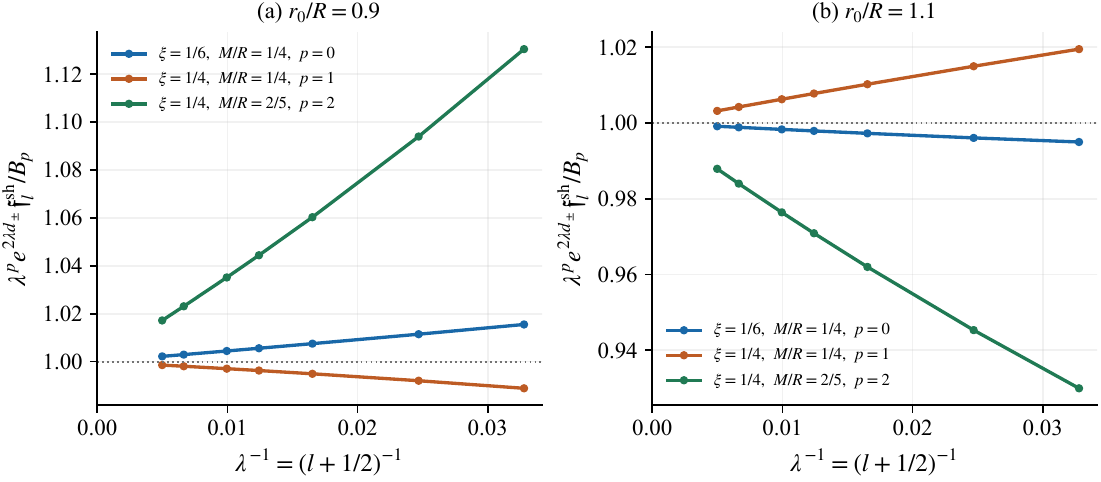}
\caption{Large-$l$ shell reflection for a charge at (a)~$r_0/R = 0.9$ and (b)~$r_0/R = 1.1$. Each numerical reflected mode is normalised by its predicted leading asymptotic $B_p \lambda^{-p} e^{-2\lambda d_\pm}$, testing the generic derivative jump ($p=0$), the potential step at $\xi=1/4$ ($p=1$), and the potential-gradient jump at $(\xi,\epsilon) = (1/4, 2/5)$ ($p=2$).}
\label{fig:reflection}
\end{figure}

\paragraph*{Cancelled potential step ($\xi = 1/4$, $\epsilon = 2/5$).}
Both $g$ and $\Delta V$ vanish at this point. The first discontinuity occurs in the potential gradient,
$\Delta\dot V=(\partial_{\tau_L}V)_{\rm in}-(\partial_{\tau_L}V)_{\rm out}=-48\sqrt{5}/25$.
On each smooth side the local WKB branches have logarithmic derivatives
\[
 S_\pm^{\rm loc}=\pm\left(\lambda+\frac{V}{2\lambda}\right)
 -\frac{\partial_{\tau_L}V}{4\lambda^2}+O(\lambda^{-3}).
\]
Matching these branches at the shell gives a leading field reflection coefficient $\Delta\dot V/(8\lambda^3)$ for incidence from either side. Radial differentiation gives opposite signs for the two reflected forces.
For fixed $y\ne1$, the leading reflected force modes are
\[
 \mathfrak f_l^{\rm sh,in}\sim
 -\frac{6\sqrt{5}}{25\sqrt{f_0}}\,\lambda^{-2}e^{-2\lambda d_-},
 \qquad
 \mathfrak f_l^{\rm out}\sim
 +\frac{6\sqrt{5}}{25\sqrt{f_0}}\,\lambda^{-2}e^{-2\lambda d_+}.
\]
Figure~\ref{fig:reflection} illustrates all three reflection laws at $y=0.9$ and $y=1.1$.

As the charge approaches the shell, $d_\pm$ tends to zero. To control the sum in this limit, we use a uniform estimate for the full regularised modes. Let $I_-=[1-\delta,1]$ and $I_+=[1,1+\delta]$, with the endpoint values defined by the respective one-sided limits. Appendix~\ref{app:uniform} shows that for some $\delta>0$, $C<\infty$ and $l_0$,
\begin{equation}
 \label{eq:uniform-shell}
 \sup_{y\in I_-}|\mathfrak f_l^{\rm in}(y)|
 +\sup_{y\in I_+}|\mathfrak f_l^{\rm out}(y)|
 \leq \frac{C}{(l+1/2)^2},\qquad l\geq l_0 .
\end{equation}
The Weierstrass M-test gives absolute and uniform convergence on each interval. For $L\geq l_0$, the remainder on either side is bounded by
$C\sum_{l>L}(l+1/2)^{-2}\leq C/(L+1/2)$, independently of $y$.
Each mode extends continuously to the shell from its own side. Hence, writing $\mathfrak f_l$ for the appropriate interior or exterior mode, we obtain
\begin{equation}
 \label{eq:shell-interchange}
 \lim_{y\to1^\pm}\sum_{l=0}^{\infty}\mathfrak f_l(y)
 =\sum_{l=0}^{\infty}\lim_{y\to1^\pm}\mathfrak f_l(y).
\end{equation}
These limits describe a charge approaching the shell from either smooth region. A charge placed directly on the shell would require a separate regularisation prescription.

\section{Finite-compactness response and force reversals}
\label{sec:numeric}

At small compactness, the self-force is affine in $\xi$ and linear in $\epsilon$. At finite compactness, however, strong gravitational redshift at the shell ($f_R = 1 - 2\epsilon \to 0$ as $\epsilon \to 1/2$) amplifies the negative distributional shell curvature relative to the positive de Sitter core curvature. This non-linear bulk--shell competition drives sign reversals of both the interior and exterior forces and controls the migration of radial force zeros.

\subsection{Compactness and coupling dependence}

We evaluate the exact mode sums~(\ref{eq:out}) and~(\ref{eq:in}) at high working precision (50 digits) with the local tail subtraction of appendix~\ref{app:conv} applied in the interior; full truncation and convergence tests are collected in appendix~\ref{app:conv}.

Figure~\ref{fig:compact} follows the conformally coupled scalar ($\xi = 1/6$) at $y = 1/2$ and $y = 2$ from $\epsilon = 0.025$ ($R/M = 40$) up to $\epsilon \simeq 0.476$ ($R/M = 2.1$). At small compactness, both curves track the weak-field slopes $\mathfrak{f}^{\mathrm{in}} \simeq -0.0527\epsilon$ and $\mathfrak{f}^{\mathrm{out}} \simeq 0.211\epsilon$ from equation~(\ref{eq:weak}). As the gravastar becomes more compact, non-linear corrections bend both curves back towards zero, and both forces reverse direction between $\epsilon = 0.4$ ($R/M = 2.5$) and $\epsilon \simeq 0.476$ ($R/M = 2.1$), reaching $\mathfrak{f}^{\mathrm{in}} \simeq +0.0423$ and $\mathfrak{f}^{\mathrm{out}} \simeq -0.0952$ at $R/M = 2.1$.

\begin{figure}[htbp]
\centering
\includegraphics[width=\linewidth]{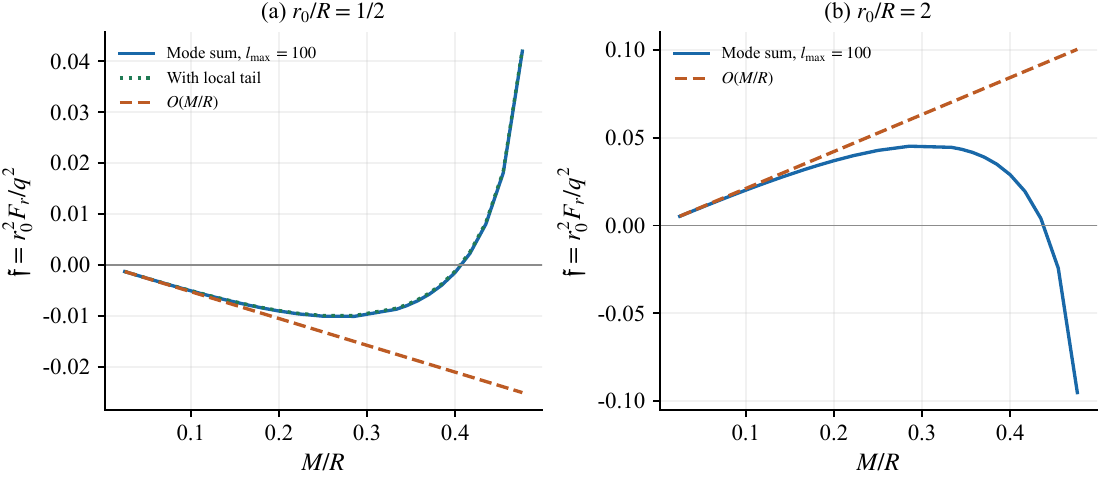}
\caption{Conformally coupled scalar self-force $\mathfrak{f} = r_0^2 F_r/q^2$ at (a)~$r_0/R = 1/2$ and (b)~$r_0/R = 2$, plotted against $M/R$. Solid curves show mode sums through $l = 100$, dashed lines give the first-order weak-field prediction~(\ref{eq:weak}), and the dotted curve in (a) includes the leading local tail correction. Positive values correspond to forces directed towards increasing $r$.}
\label{fig:compact}
\end{figure}

\begin{figure}[htbp]
\centering
\includegraphics[width=\linewidth]{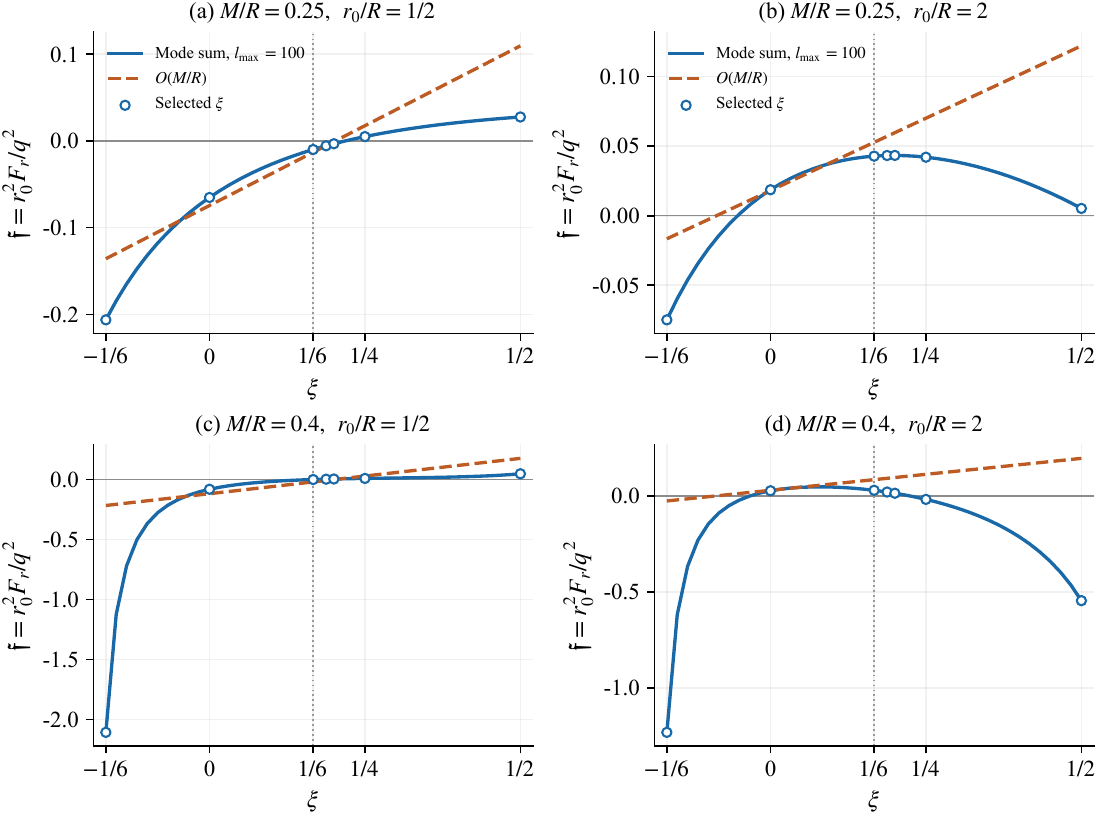}
\caption{Dimensionless self-force $\mathfrak{f} = r_0^2 F_r/q^2$ versus curvature coupling $\xi$ for $M/R = 0.25$ at (a)~$r_0/R = 1/2$ and (b)~$r_0/R = 2$, and for $M/R = 0.4$ at (c)~$r_0/R = 1/2$ and (d)~$r_0/R = 2$. Solid lines show the exact mode sums (with local tail acceleration in the interior), dashed lines give the first-order prediction, open circles mark the couplings in table~\ref{tab:xi-values}, and the vertical dotted line denotes conformal coupling $\xi = 1/6$.}
\label{fig:scan}
\end{figure}

\begin{figure}[htbp]
\centering
\includegraphics[width=\linewidth]{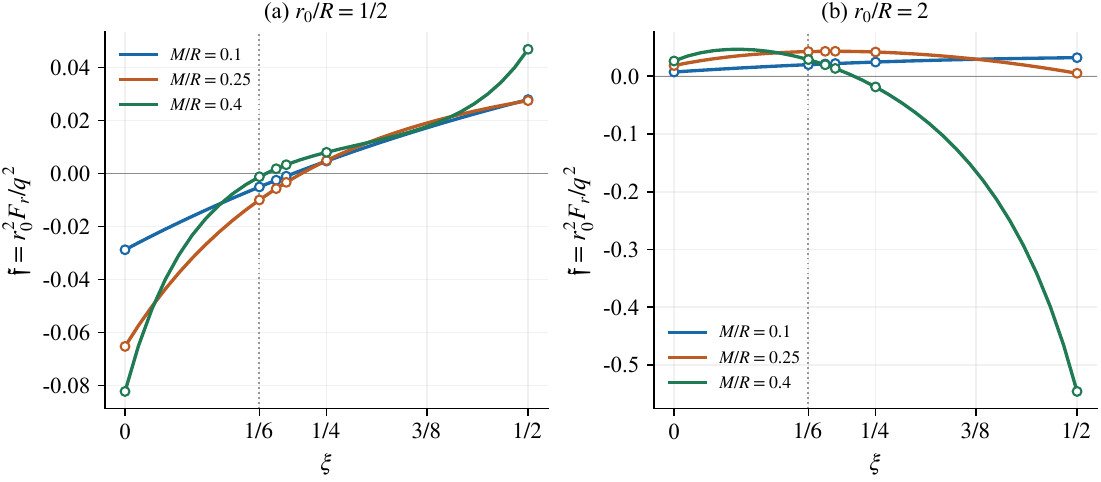}
\caption{Positive-coupling response on common axes for $M/R = 0.1, 0.25, 0.4$ at (a)~$r_0/R = 1/2$ and (b)~$r_0/R = 2$. The two larger compactnesses are also shown over the full coupling range in figure~\ref{fig:scan}; restricting this comparison to $\xi \geq 0$ resolves features compressed by the large negative-coupling response. In (b), increasing compactness bends the exterior curve downward at large $\xi$, reversing the force sign between $\xi = 1/5$ and $1/4$ at $M/R = 0.4$.}
\label{fig:positive}
\end{figure}

The dependence on $\xi$ at fixed compactness ($\epsilon = 0.1, 0.25, 0.4$) is shown in figures~\ref{fig:scan} and~\ref{fig:positive}, with benchmark values for seven representative couplings listed in table~\ref{tab:xi-values}. Because $\xi$ enters the denominators of the matching coefficients~(\ref{eq:E}) and~(\ref{eq:k}) weighted by $1/f_R$, departures from the affine weak-field prediction grow rapidly with compactness. At $\epsilon = 0.4$, the interior force switches from inward to outward between $\xi = 1/6$ and $3/16$, while the exterior force turns from outward to inward between $\xi = 1/5$ and $1/4$. At $\xi = 1/2$, the exact exterior force reaches $-0.546$, completely reversing the weak-field prediction of $+0.195$; similarly, at $\xi = -1/6$, both interior and exterior forces grow sharply negative as $\xi$ approaches the negative static pole analysed in section~\ref{sec:stability}.

\begin{table}[htbp]
\centering
\caption{Dimensionless self-force $\mathfrak{f}$ at $r_0/R = 1/2$ (in) and $2$ (out), computed through $l = 200$ with the leading local tail correction included in the interior. Positive entries denote forces towards increasing $r$.}
\label{tab:xi-values}
\smallskip
\setlength{\tabcolsep}{7pt}
\begin{tabular}{r rr rr rr}
\toprule
& \multicolumn{2}{c}{$M/R=0.1$} & \multicolumn{2}{c}{$M/R=0.25$}
& \multicolumn{2}{c}{$M/R=0.4$}\\
\cmidrule(lr){2-3}\cmidrule(lr){4-5}\cmidrule(lr){6-7}
$\xi$ & in & out & in & out & in & out\\
\midrule
$-1/6$ & $-0.059777$ & $-0.011645$ & $-0.206268$ & $-0.074808$ & $-2.107240$ & $-1.231329$ \\
$0$    & $-0.028745$ & $0.007382$  & $-0.065226$ & $0.018617$  & $-0.082215$ & $0.026480$  \\
$1/6$  & $-0.005056$ & $0.020127$  & $-0.009955$ & $0.042762$  & $-0.001204$ & $0.028877$  \\
$3/16$ & $-0.002499$ & $0.021359$  & $-0.005688$ & $0.043214$  & $0.001817$  & $0.019855$  \\
$1/5$  & $-0.001003$ & $0.022063$  & $-0.003318$ & $0.043270$  & $0.003346$  & $0.013575$  \\
$1/4$  & $0.004714$  & $0.024628$  & $0.004928$  & $0.042002$  & $0.008026$  & $-0.018479$ \\
$1/2$  & $0.027909$  & $0.032175$  & $0.027530$  & $0.005212$  & $0.046904$  & $-0.545714$ \\
\bottomrule
\end{tabular}
\end{table}

\subsection{Monopole response and bulk--shell competition}

To understand the reversals of exterior self-forces analytically, we separate exterior propagation from interior matching by introducing dimensionless Schwarzschild basis functions $p_l(\rho) \propto P_l(\rho/\epsilon - 1)$ and $d_l(\rho) \propto Q_l(\rho/\epsilon - 1)$, normalised such that $p_l \sim \rho^l$ and $d_l \sim \rho^{-l-1}$ as $\rho \to \infty$. Writing the matched exterior solution as $p_l + c_l d_l$ and setting $A_0 = -c_0$ and $A_1 = -2c_1$, with $p_0 = 1$ and $d_0(\rho) = -\log(1 - 2\epsilon/\rho)/(2\epsilon)$, the shell junction condition gives the exact monopole coefficient
\begin{equation}
 \label{eq:exactmono}
 A_0 = -\frac{\Lambda_0}{d_0'(1) - \Lambda_0 d_0(1)},
\end{equation}
where primes denote $\rho$-derivatives and $\Lambda_0 = R u_0'(R)/u_0(R) - 6\xi\epsilon/f_R$ is the exterior logarithmic derivative just outside the shell. Expanding the exterior force~(\ref{eq:out}) at large radius ($y \gg 1$) yields
\begin{equation}
 \label{eq:far}
 \mathfrak{f}^{\mathrm{out}}
 = \frac{A_0}{y} + \frac{2\epsilon A_0}{y^2}
   + \frac{(23/6)\epsilon^2 A_0 + A_1}{y^3} + O(y^{-4}),
\end{equation}
where the $y^{-2}$ term is a Schwarzschild propagation correction to the monopole.

Equation~(\ref{eq:exactmono}) exposes the physical mechanism behind the finite-compactness sign reversal. At small compactness, $R u_0'(R)/u_0(R) = 8\xi\epsilon + O(\epsilon^2)$ dominates the shell jump $-6\xi\epsilon$, leaving $\Lambda_0 = 2\xi\epsilon + O(\epsilon^2)$ and hence $A_0 = 2\xi\epsilon + O(\epsilon^2)$ (along with $A_1 = \tfrac{2}{5}(1 - 2\xi)\epsilon + O(\epsilon^2)$). For minimal coupling ($\xi = 0$), the regular monopole is constant everywhere and $A_0 = 0$ identically; for $\xi \neq 0$, the leading far-zone force $q^2 R A_0/r_0^3$ encodes the compactness and interior structure through $A_0(\epsilon, \xi)$. Whenever $|A_1/A_0| \gg 1$, the monopole and dipole terms balance at the crossover radius $y \simeq \sqrt{|A_1/A_0|}$ (which shrinks from $42.0$ to $4.18$ at $\epsilon = 0.1$ as $\xi$ increases from $10^{-4}$ to $10^{-2}$).

As $\epsilon$ increases at fixed positive coupling, the redshift factor $1/f_R$ amplifies the negative shell contribution $-6\xi\epsilon/f_R$ faster than the interior bulk derivative grows. Because $d_0(1) > 0$ and $d_0'(1) = -1/f_R < 0$, the denominator in~(\ref{eq:exactmono}) remains strictly negative while $\Lambda_0$ decreases through zero. Consequently, $A_0$ undergoes a smooth sign reversal whenever $\Lambda_0 = 0$—that is, when the shell jump exactly cancels the interior logarithmic derivative, leaving the exterior monopole flat at the shell. For $\xi = 1/2$, $A_0$ drops from $0.0622$ at $\epsilon = 0.10$ to $0.0246$ at $\epsilon = 0.25$, passes through a simple zero at $\epsilon_* \simeq 0.273522$ (where $A_1 \simeq -0.0435$ and $\partial_\epsilon A_0 \simeq -1.217$), and reaches $-0.617$ at $\epsilon = 0.40$.

\subsection{Radial profiles, force zeros, and escape to infinity}

\begin{figure}[htbp]
\centering
\includegraphics[width=\linewidth]{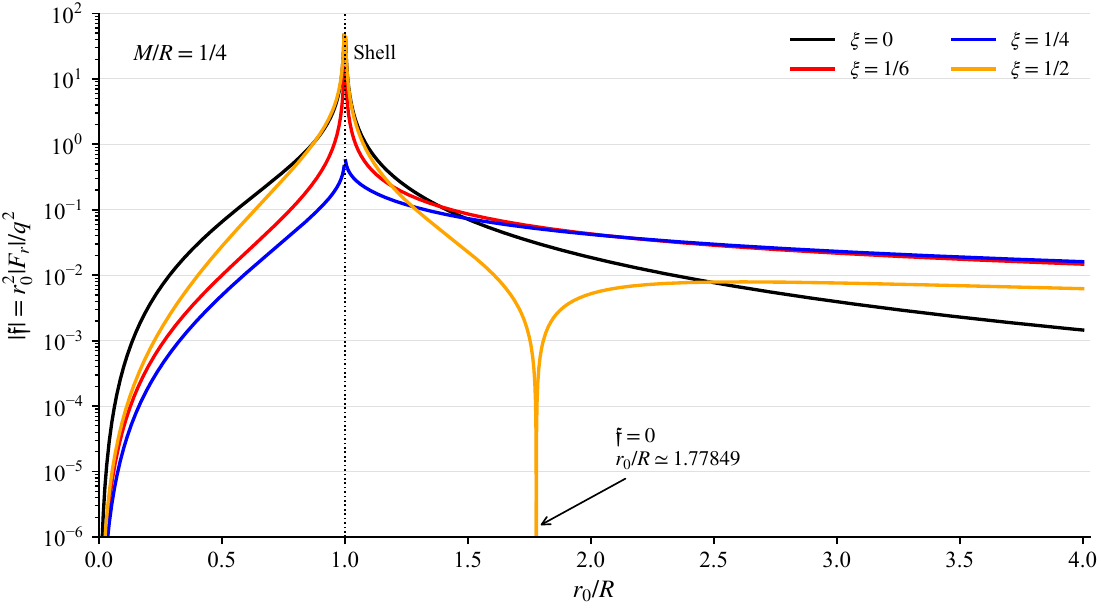}
\caption{Magnitude of the dimensionless radial self-force, $|\mathfrak{f}|=r_0^2|F_r|/q^2$, versus $r_0/R$ at $M/R=1/4$. Black, red, blue, and orange curves correspond to $\xi=0,1/6,1/4,1/2$, respectively. Interior and exterior branches are drawn separately, with the shell marked at $r_0/R=1$. The mode sums use $l_{\max}=400$ away from the shell and $2200$ near it; the nearest samples are at $r_0/R=0.997$ and $1.003$. The displayed logarithmic range is $10^{-6}\leq|\mathfrak{f}|\leq10^2$. The orange exterior branch reverses sign at $r_0/R\simeq1.77849$; the force directions are discussed in the text.}
\label{fig:position}
\end{figure}

Figure~\ref{fig:position} complements the fixed-position scans by showing the radial profile at $M/R=1/4$ for $\xi=0,1/6,1/4,1/2$. The logarithmic ordinate displays the magnitude $|\mathfrak{f}|=r_0^2|F_r|/q^2$; the direction of the force must therefore be read from the signed mode sums.
In the interior, the force is inward for $\xi=0$ and $1/6$, and outward for $\xi=1/4$ and $1/2$. All four profiles tend to zero towards the centre, with the smallest-radius samples consistent with $\mathfrak{f}\propto y^3$ ($y=r_0/R$), or $F_r\propto r_0$ after restoring the position-dependent force unit. Close to the shell, the much weaker growth of the $\xi=1/4$ profile illustrates the cancellation of the inverse-distance term: at this compactness the logarithmic singularity remains, as described in section~\ref{sec:surface}.

In the exterior, the force remains outward for $\xi=0,1/6,1/4$. For $\xi=1/2$, it is inward just outside the shell, changes sign at $y\simeq1.77849$, and is outward beyond that radius. The sharp dip in the magnitude is thus a true force zero, rather than a finite positive minimum; the zero itself cannot be represented on a logarithmic ordinate. Farther out, the minimally coupled profile decays more rapidly than the non-minimal profiles, consistent with the absence of the monopole term $A_0/y$ in equation~(\ref{eq:far}). These position scans separate the one-sided shell behaviour from a smooth force reversal at an ordinary exterior point.

Comparing the limiting signs near the centre~(\ref{eq:centre}) and at infinity~(\ref{eq:weakfar}) with the one-sided near-shell signs~(\ref{eq:shell}) shows immediately that the self-force must vanish at intermediate radii for broad ranges of $\xi$. At first order in compactness, continuity guarantees at least one interior zero for $1/5 < \xi < 1/4$ and at least one exterior zero for $\xi < 0$ or $\xi > 1/4$.

\begin{figure}[htbp]
\centering
\includegraphics[width=\linewidth]{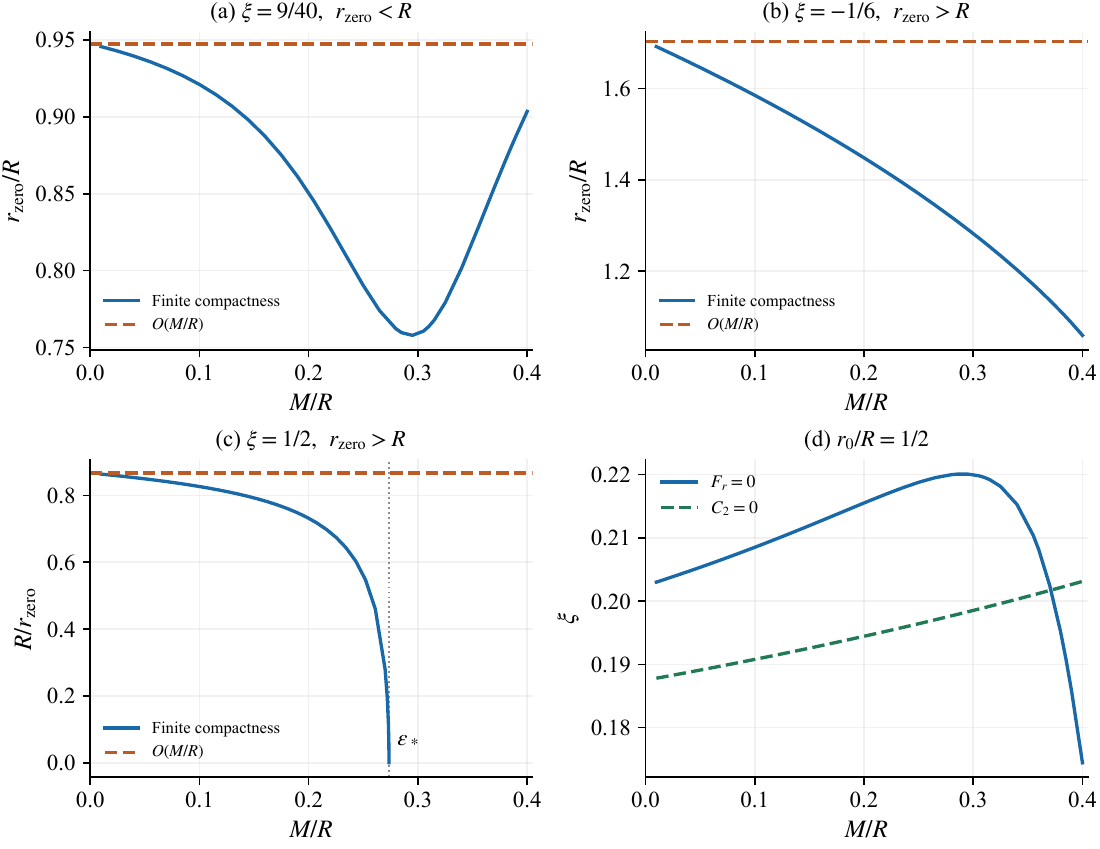}
\caption{Compactness dependence of radial self-force zeros: (a)~interior $\xi = 9/40$ branch; (b)~exterior $\xi = -1/6$ branch; (c)~reciprocal radius $R/r_{\mathrm{zero}}$ of the exterior $\xi = 1/2$ branch, vanishing at the monopole reversal $\epsilon_*$; and (d)~comparison at $r_0/R = 1/2$ between the coupling at which the total force vanishes and that at which the local tail coefficient $C_2$ vanishes. Horizontal dashed lines in (a)--(c) mark the weak-field roots. Each finite-compactness curve uses 33 independently calculated points, except (c), which uses 36 points together with its analytical endpoint, with sampling concentrated near the bends and the escaping endpoint.}
\label{fig:zeros}
\end{figure}

Table~\ref{tab:radial-zeros} and figure~\ref{fig:zeros} track three representative zero branches at finite compactness:
\begin{itemize}
 \item \emph{Interior branch ($\xi = 9/40$):} The zero first moves inwards from $y \simeq 0.946$ ($\epsilon = 0.01$) to a minimum $y \simeq 0.759$ ($\epsilon = 0.30$), before turning back towards the shell ($y \simeq 0.903$ at $\epsilon = 0.40$).
 \item \emph{Negative-coupling exterior branch ($\xi = -1/6$):} The zero migrates monotonically inwards towards the shell, from $y \simeq 1.703$ in the weak-field limit to $y \simeq 1.059$ at $\epsilon = 0.40$. Along both this branch and the interior $\xi = 9/40$ branch, the force crosses from outward to inward with increasing radius.
 \item \emph{Positive-coupling exterior branch ($\xi = 1/2$):} Here the force crosses from inward to outward, and the zero moves outwards as $\epsilon$ increases, disappearing from the exterior above $\epsilon_*$.
\end{itemize}

\begin{table}[htbp]
\centering
\caption{Zero-force radii $r_{\mathrm{zero}}/R$ along three tracked branches. The weak-field row gives the root of the $O(\epsilon)$ coefficient in~(\ref{eq:weak}). A dash indicates that no root was found over $1.005 \le y \le 1000$.}
\label{tab:radial-zeros}
\smallskip
\setlength{\tabcolsep}{7pt}
\begin{tabular}{rrrr}
\toprule
$M/R$ & In, $\xi=9/40$ & Out, $\xi=-1/6$ & Out, $\xi=1/2$\\
\midrule
weak field & 0.947347341 & 1.702831503 & 1.153468823\\
0.1        & 0.920999894 & 1.585189449 & 1.209738968\\
0.25       & 0.790331081 & 1.369867154 & 1.778492730\\
0.4        & 0.903446847 & 1.059432822 & \textemdash\\
\bottomrule
\end{tabular}
\end{table}

\begin{figure}[htbp]
\centering
\includegraphics[width=\linewidth]{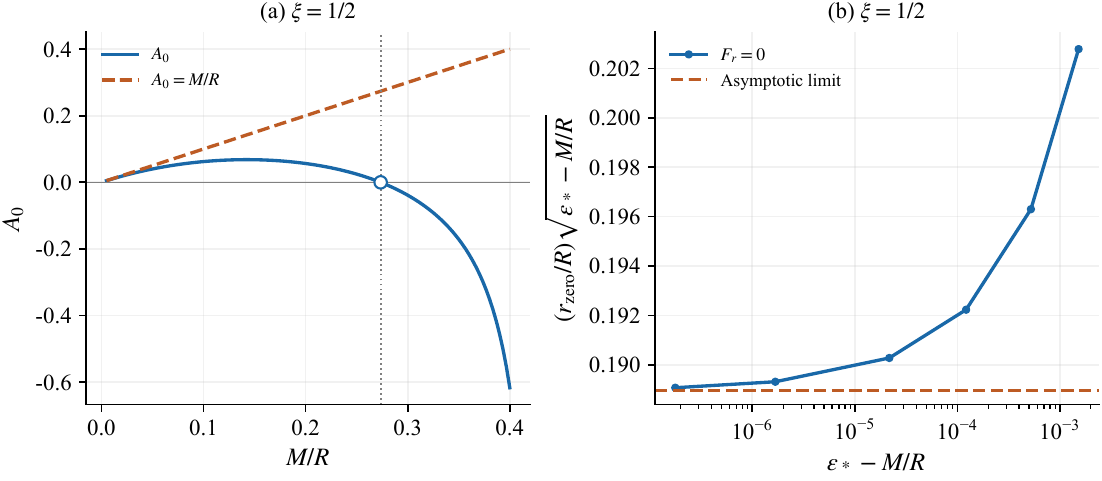}
\caption{Monopole reversal and zero-branch escape at $\xi = 1/2$. (a)~The exact monopole coefficient $A_0$ vanishes at $\epsilon_* \simeq 0.273522$, departing strongly from the weak-field line $A_0 = \epsilon$. (b)~The rescaled root $(r_{\mathrm{zero}}/R)\sqrt{\epsilon_* - \epsilon}$ approaches the analytical limit~(\ref{eq:escape}) as $\epsilon \to \epsilon_*^-$.}
\label{fig:escape}
\end{figure}

The escape of the exterior $\xi = 1/2$ zero is driven directly by the monopole sign reversal at $\epsilon_*$: since the dipole coefficient $A_1(\epsilon_*)$ remains negative when $A_0$ vanishes, balancing the $y^{-1}$ and $y^{-3}$ terms in equation~(\ref{eq:far}) as $\epsilon \to \epsilon_*^-$ yields the inverse-square-root escape law
\begin{equation}
 \label{eq:escape}
 \frac{r_{\mathrm{zero}}}{R}
 \sim \sqrt{\frac{A_1(\epsilon_*)}{\partial_\epsilon A_0(\epsilon_*)}}\,
      \frac{1}{\sqrt{\epsilon_* - \epsilon}}
 = \frac{0.188954}{\sqrt{\epsilon_* - \epsilon}}.
\end{equation}
As shown in figure~\ref{fig:escape}(a), $A_0(\epsilon)$ crosses zero linearly at $\epsilon_*$, while the full mode-sum roots ($r_{\mathrm{zero}}/R \simeq 8.59$, $40.87$, and $448.93$ at $\epsilon = 0.273$, $0.2735$, and $0.2735215$) converge cleanly onto the analytical asymptote~(\ref{eq:escape}) in figure~\ref{fig:escape}(b), accounting for the disappearance of the branch for $\epsilon > \epsilon_*$.

Finally, we emphasise that radial zeros of the complete self-force are distinct from cancellations in the local high-$l$ expansion: fixing $y = 1/2$ at $\epsilon = 1/4$, the full self-force vanishes at $\xi \simeq 0.2188$, whereas the local tail coefficient $C_2$ vanishes at $\xi = 11/56 \simeq 0.1964$ (figure~\ref{fig:zeros}(d); tabulated values in appendix~\ref{app:conv}). Throughout, these zeros pertain solely to the scalar self-force rather than to full mechanical equilibrium of the charge.

\section{Static poles and linear stability of the test field}
\label{sec:stability}

\subsection{Threshold solutions and bulk--shell localisation}

A static pole of the Green function arises when a nontrivial homogeneous radial mode is simultaneously regular at the centre and decaying at spatial infinity. Defining $\mathcal{U}_l(\rho) = R^{-l} u_l(R\rho)$ and using the exterior basis $d_l(\rho)$ of section~\ref{sec:numeric}, the matching determinant reads
\begin{equation}
 \label{eq:det}
 \mathcal{D}_l = d_l(1)\mathcal{U}_l'(1) - \bigl[d_l'(1) + j d_l(1)\bigr]\mathcal{U}_l(1),
 \quad j = \frac{6\xi\epsilon}{f_R},
\end{equation}
where primes denote $\rho$-derivatives. For the monopole ($l = 0$), this determinant is proportional to the denominator of equation~(\ref{eq:exactmono}):
\begin{equation}
 \mathcal{D}_0 = -\mathcal{U}_0(1)\bigl[d_0'(1) - \Lambda_0 d_0(1)\bigr].
\end{equation}
This relation explains why monopole reversal and static poles are strictly separated along any positive-coupling sequence: as $\epsilon$ increases, $\Lambda_0$ first crosses zero ($A_0 = 0$) and must become sufficiently negative to reach $d_0'(1)/d_0(1) < 0$ before the pole condition $\mathcal{D}_0 = 0$ is met.

For each fixed $0<\epsilon<1/2$, let $\xi_-(\epsilon)<0$ and $\xi_+(\epsilon)>0$ denote the first roots of $D_0=0$ reached as $\xi$ decreases or increases from zero, respectively.
Appendix~\ref{app:thresholds} shows that both roots exist throughout this compactness range and that the corresponding monopole profiles can be chosen strictly positive.
Table~\ref{tab:scalar-thresholds} gives representative numerical values. The location of the maximum of the threshold profile differs between the two branches.
Because the homogeneous monopole satisfies $(r^2 f u_0')' = 12\xi H^2 r^2 u_0$ in the de Sitter core with $u_0(0) = 1$, a nodeless solution ($u_0 > 0$) has $u_0'(r) > 0$ throughout $0 < r < R$ on the positive branch ($\xi_+ > 0$) and $u_0'(r) < 0$ on the negative branch ($\xi_- < 0$), while outside the shell it decays monotonically as $d_0(\rho)$. Physically, the two branches reflect the inverted roles of core and shell:
\begin{itemize}
 \item For $\xi > 0$, the de Sitter core acts as a repulsive barrier while the thin shell provides an attractive $\delta$-well; the $\xi_+$ threshold mode therefore rises from unity at the centre to its peak at the shell (\emph{shell-localised} mode).
 \item For $\xi < 0$, the de Sitter core becomes an attractive well while the shell acts as a repulsive barrier; the $\xi_-$ threshold mode peaks at the centre and decreases to $0.44\text{--}0.51$ at the shell across $0.01 \le \epsilon \le 0.49$ (\emph{core-localised} mode).
\end{itemize}

\begin{table}[!htb]
\centering
\caption{First nodeless static monopole thresholds $\xi_\pm(\epsilon)$. The test scalar field admits no exponentially growing mode for $\xi_- < \xi < \xi_+$, while each endpoint supports a zero-frequency resonance.}
\label{tab:scalar-thresholds}
\smallskip
\setlength{\tabcolsep}{7pt}
\begin{tabular}{rrr}
\toprule
$M/R$ & $\xi_-$ & $\xi_+$\\
\midrule
0.1  & $-1.528330608$ & $5.783865695$ \\
0.25 & $-0.473030226$ & $1.740271519$ \\
0.4  & $-0.190473110$ & $0.668348783$ \\
0.45 & $-0.127634821$ & $0.435379127$ \\
0.49 & $-0.069905326$ & $0.228450967$ \\
\bottomrule
\end{tabular}
\end{table}

\subsection{Quadratic form and onset of monopole instability}

To establish the spectral meaning of $\xi_\pm$, consider a source-free perturbation $\phi(t, r, \theta) \propto e^{-i\omega t} h_l(r) P_l(\cos\theta)$. Equation~(\ref{eq:radial}) generalises to the Sturm--Liouville eigenvalue problem
\begin{equation}
 \label{eq:spectrum}
 -(r^2 f h_l')' + \bigl[l(l + 1) + \xi r^2\mathcal{R}\bigr] h_l
 = \omega^2 \frac{r^2}{f}\,h_l,
\end{equation}
with strictly positive weight $r^2/f$. On regular compactly supported test functions $\psi(r)$, the associated quadratic form is
\begin{equation}
 \label{eq:form}
 \begin{aligned}
  Q_{l,\xi}[\psi] &= \int_0^\infty \bigl(r^2 f |\psi'|^2 + l(l + 1)|\psi|^2\bigr)\,\mathrm{d}r
                     + \xi W[\psi], \\
  W[\psi] &= 12H^2 \int_0^R r^2 |\psi|^2\,\mathrm{d}r - 6M|\psi(R)|^2.
 \end{aligned}
\end{equation}
We take the radial Hilbert space to be $\mathcal H=L^2((0,\infty),r^2 f^{-1}\,\mathrm{d}r)$.
The form domain is the completion of regular, compactly supported radial test functions, continuous across $r=R$, in the norm
\begin{equation}
 \|\psi\|_{\mathrm{form},l}^2
 =\|\psi\|_{\mathcal H}^2
 +\int_0^\infty
\left[r^2f|\psi'|^2+l(l+1)|\psi|^2\right]\mathrm{d}r.    
\end{equation}
The shell term in $W[\psi]$ is well defined by the common trace $\psi(R)$. 
The derivative jump at the shell enters the domain of the associated operator through the junction condition.
Notice how $W[\psi]$ encapsulates the bulk--shell competition directly: for a constant profile $\psi = 1$, the de Sitter core contributes $+8M$ and the shell contributes $-6M$, leaving the net weak-field coefficient $+2M$.

At either nodeless threshold $\xi_c \in \{\xi_-, \xi_+\}$, the matched monopole $h(r)$ can be chosen strictly positive everywhere. Writing $\psi = h(\psi/h)$ and integrating by parts gives
\begin{equation}
 \label{eq:gs}
 Q_{0,\xi_\pm}[\psi]
 = \int_0^\infty r^2 f h^2
   \left|\frac{\mathrm{d}}{\mathrm{d}r}\!\left(\frac{\psi}{h}\right)\right|^2 \mathrm{d}r
 \ge 0,
\end{equation}
where the integration-by-parts boundary term at $r = R$ cancels the shell term in $W[\psi]$ via equation~(\ref{eq:jumps}). Because $Q_{0,\xi}$ is affine in $\xi$, it remains non-negative throughout $\xi_- \le \xi \le \xi_+$; adding the non-negative centrifugal term $l(l+1)\int|\psi|^2\,\mathrm{d}r$ guarantees that \emph{no angular mode ($l \ge 0$) has $\omega^2 < 0$ inside $[\xi_-, \xi_+]$}.

At $\xi = \xi_c$, the threshold solution decays as $h \sim 1/r$ at infinity: its gradient energy $T = \int_0^\infty r^2 f |h'|^2\,\mathrm{d}r$ is finite and satisfies $W[h] = -T/\xi_c$, whereas its weighted $L^2$ norm diverges, identifying $h$ as a zero-frequency resonance. Stepping past either threshold ($\xi > \xi_+$ or $\xi < \xi_-$) immediately yields $Q_{0,\xi}[h] = (\xi - \xi_c)W[h] < 0$. Applying a smooth large-radius cutoff produces normalisable trial functions with strictly negative quadratic form. Since the asymptotically flat exterior has its continuous spectrum starting at $\omega^2 = 0$, the variational principle guarantees a bound state with $\omega^2 < 0$, and hence an exponentially growing monopole mode, immediately outside $[\xi_-, \xi_+]$.

To verify the unstable modes directly, we set $\omega = i\kappa/R$ ($\kappa > 0$) and integrate the Riccati equation for the monopole logarithmic derivative $s = \partial_\rho\log h$,
\begin{equation}
 \label{eq:growing}
 \frac{\mathrm{d}s}{\mathrm{d}\rho}
 = \frac{\xi R^2\mathcal{R}_{\mathrm{bulk}}}{f}
   + \frac{\kappa^2}{f^2}
   - \left(\frac{2}{\rho} + \frac{\partial_\rho f}{f}\right)s - s^2,
\end{equation}
outwards from the centre and inwards from spatial infinity. Matching at $\rho = 1$ yields well-converged growth rates $\kappa = 0.161585$ at $(\epsilon, \xi) = (0.4, -0.21)$ and $\kappa = 0.102280$ at $(0.4, 0.70)$ (normalised to asymptotic time $e^{\kappa t/R}$; varying the integration tolerance and outer boundary shifts these values by less than $3 \times 10^{-10}$).

\subsection{Exterior monopole residue and domain of validity}

\begin{figure}[!htbp]
\centering
\includegraphics[width=\linewidth]{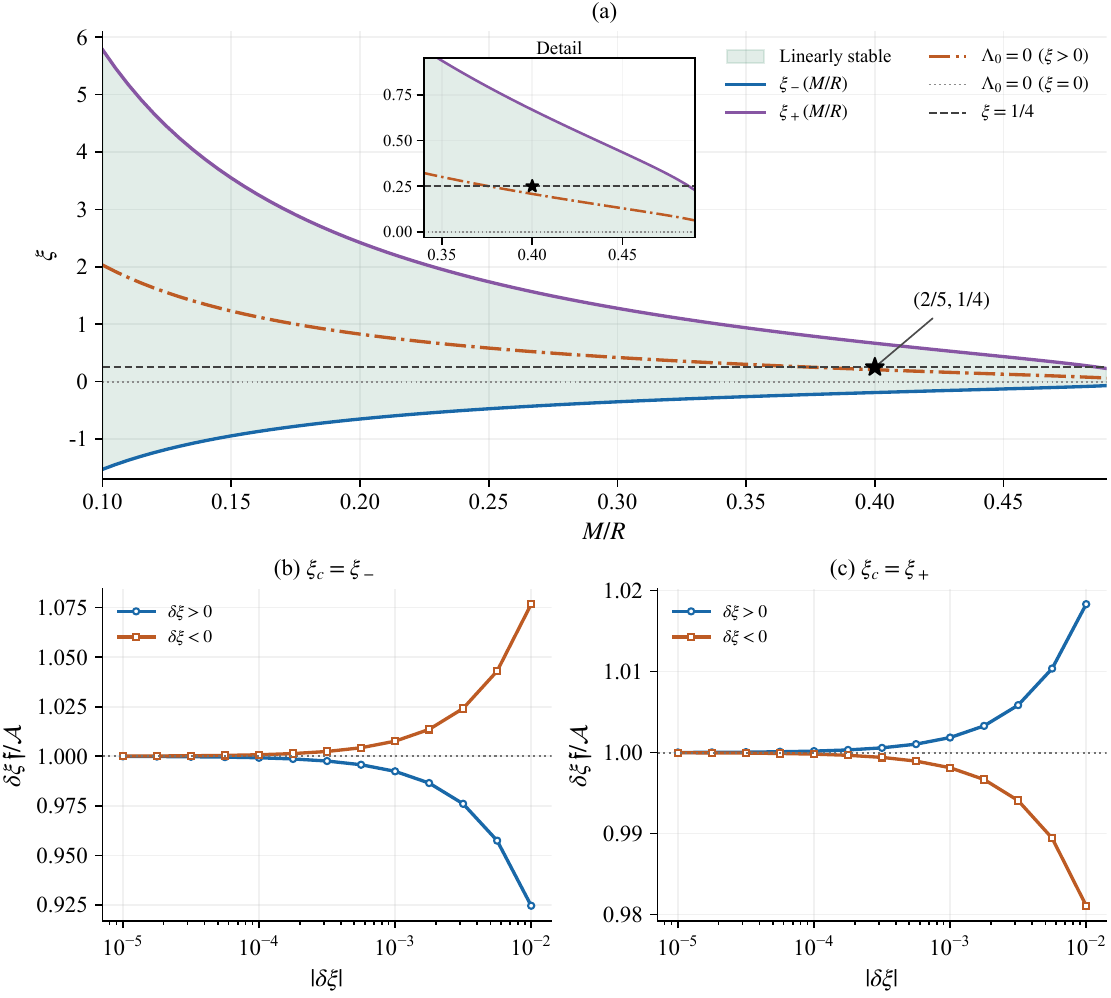}
\caption{Nodeless monopole stability thresholds, monopole reversal, and pole residues. (a)~Parameter plane showing the linearly stable region $\xi_-(\epsilon)<\xi<\xi_+(\epsilon)$ (shaded), the nontrivial positive-coupling solution of $\Lambda_0=0$ (dash-dotted), the trivial monopole-zero branch $\xi=0$ (dotted), the near-shell cancellation line $\xi=1/4$ (dashed), and the simultaneous cancellation of the shell derivative jump and potential step at $(\epsilon,\xi)=(2/5,1/4)$ (star); the inset resolves the high-compactness region. (b),~(c)~Normalised exterior self-force $\delta\xi\,\mathfrak{f}/\mathcal{A}$ across the negative ($\xi_c=\xi_-$) and positive ($\xi_c=\xi_+$) poles, respectively, at $M/R=0.4$ and $r_0/R=2$, where $\delta\xi=\xi-\xi_c$. The two signs of $\delta\xi$ are plotted separately against $|\delta\xi|$ on logarithmic axes, confirming the analytical residue~(\ref{eq:res}) without connecting across either pole.}
\label{fig:stability}
\end{figure}

Near either simple pole $\xi_c \in \{\xi_-, \xi_+\}$, the exterior self-force diverges solely through its $l = 0$ mode as $\mathfrak{f} = \mathcal{A}/(\xi - \xi_c) + O(1)$. Differentiating the determinant~(\ref{eq:det}) gives the analytical residue
\begin{equation}
 \label{eq:res}
 \mathcal{A}
 = y^2\sqrt{f_0}\,d_0(y)d_0'(y)
   \left.\frac{-\bigl[\mathcal{U}_0'(1) - j\mathcal{U}_0(1)\bigr]}
              {\partial_\xi\mathcal{D}_0}\right|_{\xi_c}.
\end{equation}
At $\epsilon = 0.4$ and $y = 2$, this predicts $\mathcal{A}_- \simeq -0.035630$ and $\mathcal{A}_+ \simeq 0.145089$. Figures~\ref{fig:stability}(b) and~(c) show that $(\xi - \xi_c)\mathfrak{f}/\mathcal{A}$ approaches unity cleanly from both sides of each pole. Figure~\ref{fig:stability}(a) combines the stability thresholds with the nontrivial monopole-reversal curve and the near-shell cancellation line $\xi=1/4$, distinguishing the far-zone sign change from the special short-distance cancellation at $(\epsilon,\xi)=(2/5,1/4)$.

Viewed at fixed coupling, the first static pole occurs at $\epsilon_c \simeq 0.4186$ for $\xi = -1/6$ and $\epsilon_c \simeq 0.4358$ for $\xi = 1/2$. Every entry in table~\ref{tab:xi-values} therefore lies strictly inside the linearly stable window $\xi_- < \xi < \xi_+$. In particular, for $\xi = 1/2$, the exterior monopole reversal and escape of the radial zero at $\epsilon_* \simeq 0.2735$ occur well inside the stable regime, long before the onset of instability at $\epsilon_c \simeq 0.4358$. Beyond $\epsilon_c$, even where the static matching determinant is nonzero, the stationary Green function represents only a formal static response rather than the generic late-time retarded field of a physical charge.

\FloatBarrier

\section{Discussion and conclusions}
\label{sec:disc}

A static scalar charge outside a Schwarzschild black hole experiences zero self-force for any Ricci coupling $\xi$. Replacing the event horizon by a thin-shell gravastar breaks this degeneracy through two opposing curvature sources: the positive bulk curvature $12H^2$ of the de Sitter core and the negative distributional curvature $-6M\delta(r-R)/R^2$ of the shell. Their competition governs the entire phenomenology of the self-force across length scales and compactnesses.

At long wavelengths ($r_0 \gg R$), the exterior force is controlled by the monopole coefficient $A_0(\epsilon, \xi)$. In the weak-field limit, the bulk ($+8M$) and shell ($-6M$) contributions partially cancel to recover the universal far-zone force $2\xi q^2 M/r_0^3$, independent of the gravastar radius. At finite compactness, gravitational redshift amplifies the shell term relative to the core, allowing $A_0$ to reverse sign cleanly at fixed positive coupling (for example, at $\epsilon_* \simeq 0.274$ for $\xi = 1/2$) while the surviving dipole drives the exterior force zero to infinity as $(\epsilon_* - \epsilon)^{-1/2}$. At short wavelengths ($|r_0 - R| \ll R$), by contrast, the force resolves the local discontinuity of the shell and displays a three-tier singularity hierarchy: a generic $1/(y-1)$ divergence whose sign flips at $\xi = 1/4$ when the geometric and scalar derivative jumps cancel; a logarithmic divergence controlled by the bulk potential step $\Delta V \propto (2 - 5\epsilon)$ at $\xi = 1/4$; and a finite one-sided high-$l$ sum at the special point $(\xi, \epsilon) = (1/4, 2/5)$. Comparing this behaviour with the logarithmic surface divergence of a conformally coupled scalar near a constant-density Schwarzschild star~\cite{Seenivasan:2025ysy} underscores how sensitively the near-surface self-force reflects the differentiability of the compact-object boundary.

Our spectral analysis also highlights an essential caveat for non-minimally coupled self-force studies: force reversals, cancellations in local large-$l$ asymptotics, and static Green-function poles are physically distinct phenomena. Via a quadratic-form argument, we proved that the first nodeless monopole poles $\xi_\pm(\epsilon)$ bound the exact linear stability window for all angular modes $l \ge 0$, separating a shell-localised instability for $\xi > \xi_+$ from a core-localised instability for $\xi < \xi_-$. Outside $[\xi_-, \xi_+]$, the presence of an exponentially growing monopole mode means that the static Green function yields only a formal stationary solution rather than a dynamically realised late-time limit.

Two idealisations of the present model merit future investigation. First, we have treated $\phi$ strictly as a test field on a fixed gravastar spacetime; determining whether scalar instabilities trigger dynamical scalarisation or backreact significantly on the thin shell requires a coupled scalar--gravitational perturbation analysis (and ultimately non-linear evolution). Second, replacing the distributional thin shell by a continuous transition layer of finite thickness $\Delta R$ will introduce an additional short-distance scale: while the long-wavelength monopole response and stability thresholds should deform smoothly for $\Delta R \ll R$, the $1/(y-1)$ and $\log|y-1|$ surface divergences will be regularised once $|r_0 - R| \lesssim \Delta R$, with the detailed near-surface force depending on the interior stress-energy profile.

\ack

This research is supported in part by the National Natural Science Foundation of China under Grants No. 12535002, No. 12588101, and No. 12505076, and the Ningbo Science \& Technology Bureau under program grant No. 2024DJRC010009.

\section*{Data availability}
The article provides the radial mode sums, the asymptotic coefficients used for tail acceleration, and tabulated numerical benchmarks for all parameter choices discussed in the text.

\appendix

\section{First-order matching and mode sums}
\label{app:weak}

The leading terms of the hypergeometric series~(\ref{eq:basis}) give
\begin{equation}
 \label{eq:ab}
 \begin{aligned}
  u_l &= r^l\bigl[1 + \alpha_l H^2 r^2 + O(H^4 r^4)\bigr], &
  v_l &= r^{-l-1}\bigl[1 + \beta_l H^2 r^2 + O(H^4 r^4)\bigr], \\
  \alpha_l &= \frac{l(l + 3) + 12\xi}{2(2l + 3)}, &
  \beta_l &= \frac{(l + 1)(l - 2) + 12\xi}{2(1 - 2l)}.
 \end{aligned}
\end{equation}
After subtracting $B_r$ in equation~(\ref{eq:B}), the first-order local interior mode reduces to
\begin{equation}
 \frac{q^2 H^2}{2}\left(\alpha_l + \beta_l - \tfrac{1}{2}\right)
 = \frac{q^2 H^2}{2}\,\frac{\tfrac{9}{2} - 24\xi}{(2l - 1)(2l + 3)}.
\end{equation}
Summing over $l \ge 0$ gives zero identically because $[(2l - 1)(2l + 3)]^{-1} = \tfrac{1}{4}[(2l - 1)^{-1} - (2l + 3)^{-1}]$ telescopes, with the $l = 0$ term essential for the cancellation.

The dimensionless exterior basis of section~\ref{sec:numeric} has the small-compactness expansions $p_l = \rho^l[1 - l\epsilon/\rho + O(\epsilon^2)]$ and $d_l = \rho^{-l-1}[1 + (l + 1)\epsilon/\rho + O(\epsilon^2)]$ at fixed $\rho$. At the shell, $\Lambda_l = l + (4\alpha_l - 6\xi)\epsilon + O(\epsilon^2)$ and $R D_l = -(l + 1) + [6\xi - (l + 1)]\epsilon + O(\epsilon^2)$. Equations~(\ref{eq:E}) and~(\ref{eq:k}) then yield
\begin{align}
 c_l &= -\frac{3\bigl[l + 2\xi(1 - 2l)\bigr]}{(2l + 1)(2l + 3)}\,\epsilon + O(\epsilon^2), \nonumber\\
 k_l R^{2l+1} &= \frac{3(l + 1) - 6\xi(2l + 3)}{(1 - 2l)(2l + 1)}\,\epsilon + O(\epsilon^2).
\end{align}
Substituting these coefficients into the mode sums gives, to first order in $\epsilon$,
\begin{equation}
 \label{eq:weaksums}
 \begin{aligned}
  \mathfrak{f}^{\mathrm{out}}
  &= \epsilon\sum_{l=0}^{\infty}
     \frac{3(l + 1)\bigl[l + 2\xi(1 - 2l)\bigr]}{(2l + 1)(2l + 3)}\,y^{-2l-1}
     + O(\epsilon^2), \\
  \mathfrak{f}^{\mathrm{in}}
  &= \epsilon\sum_{l=0}^{\infty}
     \frac{3l\bigl[(l + 1) - 2\xi(2l + 3)\bigr]}{(1 - 2l)(2l + 1)}\,y^{2l+1}
     + O(\epsilon^2).
 \end{aligned}
\end{equation}
Partial fractions reduce both series to the geometric series and the power series for $\operatorname{arctanh} t$; specifically, $\sum_{l\ge 0} t^{2l+1}/(2l - 1) = -t + t^2\operatorname{arctanh} t$ and $\sum_{l\ge 0} t^{2l+1}/(2l + 3) = (\operatorname{arctanh} t - t)/t^2$ for $|t| < 1$. Setting $t = 1/y$ and $t = y$ yields equations~(\ref{eq:weakout}) and~(\ref{eq:weakin}), respectively.

As a low-compactness check, summing the exact modes through $l = 89$ at $\epsilon = 10^{-5}$ (supplemented by the first-order local interior tail) gives $F_r R^3/(q^2 M) = \mathfrak{f}/(\epsilon y^2) = -1.19192529$ and $0.01803318$ at $y = 1/2$ and $2$ for $\xi = 0$, matching the closed-form predictions $-1.19192863$ and $0.01803314$. At $\xi = 1/6$, the corresponding pairs are $(-0.21067654, 0.05266904)$ from the mode sums and $(-0.21067686, 0.05266922)$ from equations~(\ref{eq:weakout}) and~(\ref{eq:weakin}).

\section{Large-\texorpdfstring{$l$}{l} subtraction and numerical convergence}
\label{app:conv}

For the dimensionless, Wronskian-normalised local radial solutions of equation~(\ref{eq:V}), the WKB product expansion takes the form
\begin{equation}
\label{eq:Uma}
 U_{\mathrm{g}} U_{\mathrm{d}}
 \sim \frac{1}{\sqrt{p}}
 \left[
  1 - \frac{V}{2\lambda^2}
    + \frac{3V^2 - \ddot{V}}{8\lambda^4}
    + O(\lambda^{-6})
 \right],
 \quad
 \ddot{V} = p V'' + \tfrac{1}{2} p' V',
\end{equation}
where overdots denote $\tau_{\mathrm{L}}$-derivatives. Substituting this expansion into the averaged radial force gives the local tail coefficients
\begin{equation}
 \label{eq:c4}
 C_2 = -\left.\frac{y^2\sqrt{f_0}}{4}
       \frac{\mathrm{d}}{\mathrm{d}\rho}\frac{V}{\sqrt{p}}\right|_{\rho=y},
 \quad
 C_4 = \left.\frac{y^2\sqrt{f_0}}{16}
       \frac{\mathrm{d}}{\mathrm{d}\rho}\frac{3V^2 - \ddot{V}}{\sqrt{p}}\right|_{\rho=y}.
\end{equation}
Before averaging across $r = r_0$, the dimensionless bare modes contain the linear singular terms $\mp \lambda/\sqrt{f_0}$ (upper sign for $r \to r_0^+$), leaving the constant $r_0^2 B_r/q^2 = -(1 - 2z)/[2(1 - z)]$. In the Schwarzschild exterior, subtracting $B_r$ alone would leave a local tail with $C_2^{\mathrm{Schw}} = -3(M/r_0)^2(1 - M/r_0)/[16(1 - 2M/r_0)^2]$; subtracting the full Schwarzschild reference field in equation~(\ref{eq:out}) cancels this entire local series.

\begin{figure}[htbp]
\centering
\includegraphics[width=\linewidth]{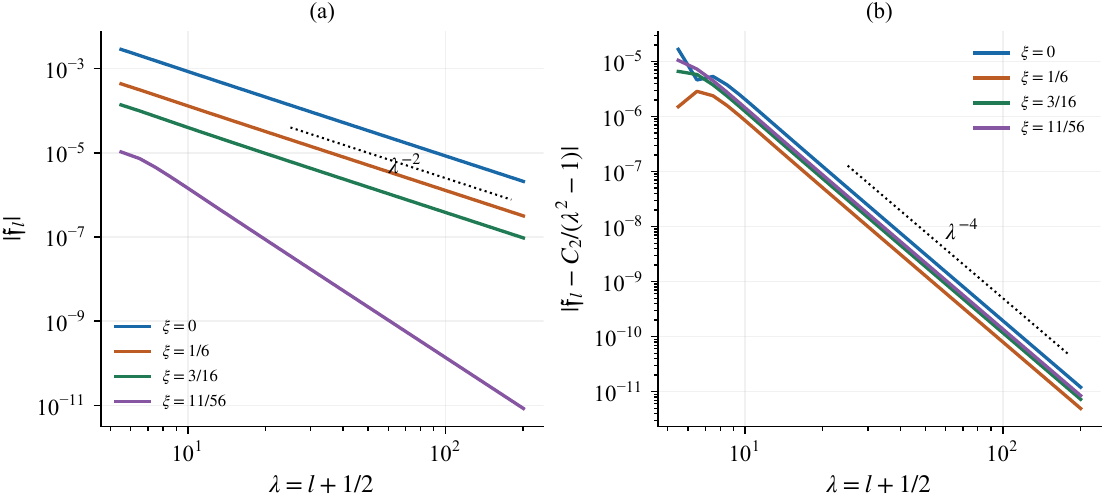}
\caption{Interior mode magnitudes at $M/R = 1/4$ and $r_0/R = 1/2$: (a)~modes after subtracting the singular constant $B_r$; (b)~modes after additionally subtracting $C_2/(\lambda^2 - 1)$. Dotted reference slopes indicate $\lambda^{-2}$ and $\lambda^{-4}$; at $\xi = 11/56$ ($C_2 = 0$), the raw modes in (a) already follow the $\lambda^{-4}$ scaling.}
\label{fig:interiortail}
\end{figure}

To accelerate convergence of the interior mode sum, we rewrite the first two local tail terms as rational sequences with zero total sum over $l \ge 0$,
\begin{equation}
 \label{eq:rational}
 \frac{C_2}{\lambda^2 - 1}
 + \frac{C_4 - C_2}{(\lambda^2 - 1)(\lambda^2 - 4)}.
\end{equation}
For a finite summation cutoff $L = l_{\max}$, their omitted tail beyond $l = L$ evaluates analytically to
\begin{equation}
 \label{eq:tails}
 \begin{aligned}
  \Delta\mathfrak{f}_L &= C_2 T_1 + \tfrac{1}{3}(C_4 - C_2)(T_2 - T_1), \\
  T_1 &= \frac{1}{2L + 1} + \frac{1}{2L + 3},
  \quad
  T_2 = \frac{1}{4}\sum_{k=0}^{3}\frac{1}{L - \tfrac{1}{2} + k}.
 \end{aligned}
\end{equation}
Adding $C_2 T_1$ alone reduces the local truncation error from $O(L^{-1})$ to $O(L^{-3})$, while including both terms improves it to $O(L^{-5})$; resolving the exponentially decaying reflected contribution additionally requires $L d_\pm \gg 1$. Table~\ref{tab:asympt} verifies the asymptotic coefficients mode by mode at $\epsilon = 1/4$ and $y = 1/2$, and figure~\ref{fig:interiortail} illustrates the resulting transition from $\lambda^{-2}$ to $\lambda^{-4}$ decay—including the direct $\lambda^{-4}$ falloff of the raw modes at $\xi_* = 11/56$, where $C_2 = 0$ and $\lambda^4\mathfrak{f}_{200} = 0.01369780$ matches $C_4 = 0.01369608$.

\begin{table}[htbp]
\centering
\caption{Local asymptotic coefficients at $\epsilon = 1/4$, $y = 1/2$. Numerical modes are evaluated at $l = 200$ using 90-digit working precision, with residual $\mathfrak{r}_l = \mathfrak{f}_l - C_2/(\lambda^2 - 1)$.}
\label{tab:asympt}
\smallskip
\setlength{\tabcolsep}{7pt}
\begin{tabular}{rrrrr}
\toprule
$\xi$ & $C_2$ & $\lambda^2\mathfrak{f}_{200}$ & $C_4 - C_2$ & $\lambda^4\mathfrak{r}_{200}$\\
\midrule
$0$     & 0.08418367 & 0.08418625 & 0.01947431 & 0.01947716\\
$1/6$   & 0.01275510 & 0.01275562 & 0.00799472 & 0.00799595\\
$3/16$  & 0.00382653 & 0.00382692 & 0.01173904 & 0.01174059\\
$11/56$ & 0          & $3.4074\times 10^{-7}$ & 0.01369608 & 0.01369780\\
\bottomrule
\end{tabular}
\end{table}

Table~\ref{tab:convergence} tracks the cutoff dependence of the conformal-coupling mode sums underlying figure~\ref{fig:compact} across $L = 25\text{--}200$. At $R/M = 4$, raising $L$ from $100$ to $200$ shifts the raw interior sum by $6.28 \times 10^{-5}$ and the leading-tail-corrected sum by $2.26 \times 10^{-9}$, while the exterior sums remain invariant to all ten displayed decimal places. Across all 21 parameter pairs in table~\ref{tab:xi-values}, increasing the cutoff from $L = 100$ to $200$ alters the tail-corrected interior values by at most $1.54 \times 10^{-7}$. In addition, three representative points from the coupling scan were cross-checked with an independent high-precision implementation to a relative difference below $2 \times 10^{-16}$, and the minimally coupled finite sums at $R/M = 4, 10$ and $y = 1/2, 2$ agreed with reference $L = 40$ values of~\cite{Zhang:2026zqs} to 20 digits.

\begin{table}[htbp]
\centering
\caption{Cutoff dependence of $\mathfrak{f}$ at conformal coupling ($\xi = 1/6$) for $r_0/R = 1/2$ (with and without the leading tail term $C_2 T_1$) and $r_0/R = 2$.}
\label{tab:convergence}
\smallskip
\setlength{\tabcolsep}{7pt}
\begin{tabular}{rrrrr}
\toprule
$R/M$ & $L$ & Interior raw & Interior with tail & Exterior\\
\midrule
2.1 & 25  & $+0.0408585959$ & $+0.0423145880$ & $-0.0951886094$ \\
2.1 & 50  & $+0.0415732990$ & $+0.0423153664$ & $-0.0951886094$ \\
2.1 & 100 & $+0.0419407890$ & $+0.0423154694$ & $-0.0951886094$ \\
2.1 & 200 & $+0.0421272139$ & $+0.0423154827$ & $-0.0951886094$ \\
4   & 25  & $-0.0104459038$ & $-0.0099551415$ & $+0.0427620160$ \\
4   & 50  & $-0.0102051334$ & $-0.0099550093$ & $+0.0427620160$ \\
4   & 100 & $-0.0100812830$ & $-0.0099549917$ & $+0.0427620160$ \\
4   & 200 & $-0.0100184481$ & $-0.0099549895$ & $+0.0427620160$ \\
10  & 25  & $-0.0052029176$ & $-0.0050563687$ & $+0.0201273566$ \\
10  & 50  & $-0.0051310437$ & $-0.0050563529$ & $+0.0201273566$ \\
10  & 100 & $-0.0050940633$ & $-0.0050563508$ & $+0.0201273566$ \\
10  & 200 & $-0.0050753002$ & $-0.0050563505$ & $+0.0201273566$ \\
\bottomrule
\end{tabular}
\end{table}

For the radial zero branches in table~\ref{tab:radial-zeros}, roots were refined at $L = 200$ using both tail terms in~(\ref{eq:tails}) for interior points; re-evaluating at $L = 300$ and dividing the residual force by the local radial slope yields estimated shifts below $1.5 \times 10^{-11}$ in $y$. Table~\ref{tab:force-tail-zeros} lists the fixed-radius comparison at $r_0/R = 1/2$ between full-force zeros and $C_2 = 0$, verified across $L = 160$ and $240$.

\begin{table}[htbp]
\centering
\caption{Curvature couplings cancelling either the complete interior self-force or its leading local tail coefficient $C_2$ at $r_0/R = 1/2$. Force roots include both tail terms in~(\ref{eq:tails}) and were verified between $L = 160$ and $240$.}
\label{tab:force-tail-zeros}
\smallskip
\setlength{\tabcolsep}{7pt}
\begin{tabular}{rrr}
\toprule
$M/R$ & Coupling with $F_r = 0$ & Coupling with $C_2 = 0$\\
\midrule
0.1  & 0.208508833 & 0.190789474 \\
0.25 & 0.218784079 & 0.196428571 \\
0.4  & 0.174438766 & 0.203125000 \\
\bottomrule
\end{tabular}
\end{table}

\section{Existence of the first monopole thresholds}
\label{app:thresholds}

Fix $0<\epsilon<1/2$ and consider the static monopole.
Its exterior solution can be eliminated from the variational problem explicitly.
Write $p(r)=r^2f(r)$ and prescribe the value $u(R)$ at the shell.
Among exterior profiles with this boundary value that vanish at infinity, the minimum of the gradient energy is
\begin{equation}
 \min \int_R^\infty p(r)|u'(r)|^2\,\mathrm{d}r
 =\beta_R |u(R)|^2,
 \quad
 \beta_R=\left(\int_R^\infty\frac{\mathrm{d}r}{p(r)}\right)^{-1}
 =\frac{2M}{-\ln(1-2M/R)}>0.
\end{equation}
Indeed, the lower bound follows from the Cauchy--Schwarz inequality applied to $u(R)=-\int_R^\infty u'(r)\,\mathrm{d}r$.
Equality holds for the decaying exterior monopole, for which $p u'$ is constant.

It therefore suffices to consider radial $H^1$ functions on the ball of radius $R$, with
\begin{equation}
 \begin{split}
 T_R[u]&=\int_0^R r^2 f|u'|^2\,\mathrm{d}r
          +\beta_R|u(R)|^2,\\
 W[u]&=12H^2\int_0^R r^2|u|^2\,\mathrm{d}r-6M|u(R)|^2 .
 \end{split}
\end{equation}
The functional $W$ takes both signs.
A nonzero profile supported strictly inside the core has $W>0$.
A profile of unit value at the shell supported in a sufficiently narrow interior layer has $W<0$.
Define
\begin{equation}
 \xi_+=\inf_{W[u]<0}\frac{T_R[u]}{-W[u]},
 \quad
 \xi_-=-\inf_{W[u]>0}\frac{T_R[u]}{W[u]} .
\end{equation}
For fixed $\epsilon<1/2$, $f$ is bounded below by $f_R>0$ in the core.
Together with the positive boundary term, this makes $T_R$ equivalent to the squared radial $H^1$ norm on the ball.
In particular, $|W[u]|\leq C T_R[u]$, so that $\xi_-<0<\xi_+$.
To see that the infima are attained, normalise a minimising sequence by $|W[u]|=1$.
A subsequence converges weakly in $H^1$ and strongly in $L^2$ on the ball.
Its shell values converge because the radial trace at $R$ is a bounded scalar-valued linear functional.
The constraint is thus preserved, and weak lower semicontinuity of $T_R$ gives a minimiser on each branch.

The Euler--Lagrange equation for either minimiser is the homogeneous interior monopole equation.
Its natural boundary condition at $R$, together with the energy-minimising exterior continuation, gives the scalar junction condition.
Each minimiser thus provides a zero of the matching determinant $D_0$.
Conversely, any nontrivial matched static monopole satisfies $T_R[u]+\xi W[u]=0$ by integration by parts.
The variational definitions then exclude any root between $\xi_-$ and zero or between zero and $\xi_+$.
Hence the two minimisers give the first thresholds on their respective branches.

Finally, replacing a real minimiser by its absolute value preserves both $T_R$ and $W$, so a nonnegative minimiser may be chosen.
An interior zero at $0<r<R$ would also require $u'=0$ there, and uniqueness for the radial equation would force $u$ to vanish identically.
The regular monopole solution at the centre is fixed by its central value, which must therefore also be nonzero.
If $u(R)=0$, the decaying exterior continuation vanishes identically; the junction condition then implies $u'(R^-)=0$, again giving the trivial solution.
Thus each minimiser is strictly positive in the core and at the shell.
Its decaying exterior continuation has the same sign at every finite radius.
Both threshold profiles are consequently nodeless.

\section{Uniform estimate for the one-sided shell limits}
\label{app:uniform}

Set $(\epsilon,\xi)=(2/5,1/4)$ and take $t=\tau_L$ with $t=0$ at $\rho=1$. Since $g=0$ in (\ref{eq:g}), the homogeneous Liouville solutions and their first derivatives are continuous at the shell. The cancellation $\Delta V=0$ makes $V$ continuous and piecewise smooth, with bounded one-sided derivatives in a fixed neighbourhood of $t=0$. With $z=2\epsilon\rho^2$, equation~(\ref{eq:V}) gives
\begin{equation}
 \label{eq:special-potential}
 V_{\rm in}+\frac15=\frac{(4-5z)(1+4z)}{20(1-z)}\geq0
 \quad(0\leq z\leq4/5),\qquad
 V_{\rm out}=-\frac{\epsilon^2}{4\rho(\rho-2\epsilon)}\geq-\frac15
 \quad(\rho\geq1).
\end{equation}
Thus $\lambda^2+V\geq1/20$ for all $l\geq0$. A homogeneous solution regular at the centre and decaying at infinity would decay at both ends of the $t$-axis. Integration by parts in (\ref{eq:V}) would then give
$\int_{\mathbb R} (|\partial_t\chi|^2+(\lambda^2+V)|\chi|^2)\,dt=0$,
as the interface terms cancel. Only the trivial solution satisfies this identity. The matched Wronskian is therefore nonzero for every $l$, and each fixed mode has finite one-sided limits.

Let $\chi_g$ and $\chi_d$ be the solutions selected at the centre and at infinity, respectively. Choose positive normalisations and orient the coordinate as $\eta=t$ for $\chi_g$ and $\eta=-t$ for $\chi_d$. Each solution behaves as a positive multiple of $e^{\lambda\eta}$ as $\eta\to-\infty$. While $\chi>0$ we have $\partial_\eta^2\chi>0$, so its initially positive derivative remains positive and $\chi$ cannot reach zero. Put $s=\partial_\eta\log\chi$, $k=(\lambda^2+V)^{1/2}$ and $b=(s-k)/(s+k)$. Then $s\geq0$, $|b|\leq1$, and $\partial_\eta s=k^2-s^2$ yields
\begin{equation}
 \label{eq:uniform-riccati}
 \partial_\eta b+2kb=-\frac{\partial_\eta k}{2k}(1-b^2).
\end{equation}
The function $b$ is continuous at $t=0$ and piecewise $C^1$, so the integrating factor can be used across the shell without an interface term. Enlarge the image of $I_-\cup I_+$ in the $t$-coordinate so that each point of the original image has a preceding interval of fixed length $a>0$ in either orientation. On this larger compact interval, $k\geq\lambda/2$ for sufficiently large $l$ and $|\partial_\eta k|/k=|\partial_\eta V|/(2k^2)\leq C\lambda^{-2}$ on each smooth piece. Integrating \eqref{eq:uniform-riccati} from $\eta-a$ to $\eta$ gives
\begin{equation}
 \label{eq:bbound}
 |b(\eta)|\leq e^{-\lambda a}+\frac{C}{\lambda^2}\int_0^a e^{-\lambda v}\,\mathrm{d}v
 =O(\lambda^{-3}).
\end{equation}
All estimates are uniform up to $t=0$. Since $s-k=2kb/(1-b)$, the logarithmic derivatives in the original orientation satisfy $S_g=\partial_t\log\chi_g=k+O(\lambda^{-2})$ and $S_d=\partial_t\log\chi_d=-k+O(\lambda^{-2})$.

Since $k=\lambda+O(\lambda^{-1})$, the constant Wronskian $W=\chi_g\partial_t\chi_d-\chi_d\partial_t\chi_g$ gives
\[
 D=\frac{2\lambda}{S_g-S_d}=-\frac{2\lambda\chi_g\chi_d}{W}
 =1+O(\lambda^{-2}),\qquad
 \partial_tD=D(S_g+S_d)=O(\lambda^{-2}).
\]
Transforming back to the radial variable, the diagonal field mode from (\ref{eq:rmode})--(\ref{eq:CW}) is $q\sqrt{f_0}\,D/(R\sqrt{p(y)})$. Factoring out $q\sqrt{f_0}/R$ leaves a symmetric kernel. Its two one-sided field-point derivatives at coincidence act on the two factors in the diagonal product. Their average is therefore half the derivative of that product, with the source prefactor held fixed. Subtracting the geometric term (\ref{eq:B}) gives
\begin{equation}
 \label{eq:uniform-bare}
 \mathfrak f_l^{\rm av}-\frac{r_0^2 B_r}{q^2}
 =\frac{y^2\sqrt{f_0}}{2}\frac{\mathrm{d}}{\mathrm{d}y}
 \left(\frac{D-1}{\sqrt{p(y)}}\right)=O(\lambda^{-2}).
\end{equation}
Here $\mathrm{d}D/\mathrm{d}y=(\partial_tD)/\sqrt{p(y)}$, $p$ is bounded away from zero, and $p'$ is bounded on each side. In the interior, (\ref{eq:uniform-bare}) is precisely the regularised mode in~(\ref{eq:in}).

For the Schwarzschild reference problem, choose a slightly enlarged interval containing $I_+$ and lying strictly in $\rho>2\epsilon$. The reference potential is smooth there. The solution $P_l(x)$, $x=\rho/\epsilon-1$, satisfies $\partial_\rho(p\,\partial_\rho P_l)=l(l+1)P_l$. At the horizon $x=1$ it equals unity and $p\,\partial_\rho P_l=0$. It therefore stays positive and nondecreasing for $x>1$. Thus $p^{1/4}P_l$ increases. The infinity-decaying solution agrees with $\chi_d$ on $I_+$ up to normalisation. The same large-$l$ estimate therefore holds for the reference mode. The two exterior $B_r$ terms coincide. Subtracting the reference version of (\ref{eq:uniform-bare}) from the gravastar version gives the mode in (\ref{eq:out}) and proves (\ref{eq:uniform-shell}).

\FloatBarrier
\bibliographystyle{iopart-num}
\bibliography{refs}

\end{document}